\documentclass[pdflatex,iicol,sn-mathphys-num]{sn-jnl}
\usepackage{graphicx}
\usepackage{amsmath,amssymb,bm}
\usepackage{booktabs,multirow,longtable,array}
\usepackage{url}
\newcolumntype{C}[1]{>{\centering\arraybackslash}p{#1}}
\usepackage{placeins}
\usepackage{bookmark}
\RequirePackage{ragged2e}
\makeatletter
\long\def\@figurecaption#1#2{{%
  \figurecaptionfont\justifying\parindent=0pt%
  {\bfseries#1}\hskip.7em#2\par}}
\long\def\@tablecaption#1#2{%
  \setbox\tabcapbox\vbox{\tablecaptionfont\justifying\parindent=0pt%
    {\bfseries #1}{\hskip2mm}#2\vphantom{y}\par}%
  \box\tabcapbox}
\makeatother

\hypersetup{colorlinks=true,allcolors=black,pdftitle={Calibration and correlation sensitivity in Cornell and screened heavy-quarkonium spectroscopy},pdfauthor={Adeel Rahmat, M. Imran Jamil and Ahmed Awan}}
\begin{document}
\title[Calibration and correlation sensitivity in heavy quarkonium]{Calibration and correlation sensitivity in Cornell and screened heavy-quarkonium spectroscopy}
\author[1]{\fnm{Adeel} \sur{Rahmat}}\email{adeelrahmat64@gmail.com}
\author[1]{\fnm{M. Imran} \sur{Jamil}}\email{imran.jamil@umt.edu.pk}
\author*[1]{\fnm{Ahmed} \sur{Awan}}\email{h.ahmadawan@gmail.com}
\affil[1]{\orgdiv{Department of Physics}, \orgname{University of Management and Technology}, \orgaddress{\street{C-II Johar Town}, \city{Lahore}, \postcode{54770}, \country{Pakistan}}}

\abstract{We examine how Cornell--screened heavy-quarkonium comparisons depend on calibration, state membership and the correlation imposed between model fluctuations. The baseline single-channel calculation covers 72 levels per flavour and potential. The extended calculation evaluates 108 levels per flavour and potential through $n=6$, with binding and finite-box checks on each level. We also calculate decay constants, annihilation widths and radiative transitions. The $\chi_{c0}(1P)\to J/\psi\,\gamma$ width agrees with experiment within 2\%, whereas the leading-order $\eta_c(1S)$ two-gluon width already exceeds the measured total width. We also generate 1000 correlated parameter-sensitivity draws at each of three reference scales. Holding the two empirical residual-score marginals fixed, we compute exact attainable bounds on the fraction of screened-below-Cornell comparisons under re-pairing. At the 10 MeV scale, the benchmark bounds are $[0.259,1.000]$ for charmonium and $[0.018,0.712]$ for bottomonium, so a majority direction is not determined by those marginals alone. We then independently refit all four common parameters of both potentials on the same eight charmonium or seven bottomonium levels, allowing a nonnegative screening mass only in the screened model. In this low-state fit charmonium selects the Cornell endpoint, $\mu=0$, while bottomonium selects $\mu=0.07870\,\mathrm{GeV}$. The bottomonium root-mean-square (RMS) calibration residual decreases from 5.98 to 5.30 MeV, and the seven-level retrospective RMS from 24.74 to 15.61 MeV, an improvement dominated by $\Upsilon(4S)$. With the minimal scalar spin--orbit coefficient the selected bottomonium screening mass becomes 0.11706 GeV. In an extended charmonium fit, assigning $\psi(4415)$ to $4S$ again selects the endpoint. Assigning $\psi(4230)$ to $4S$ and $\psi(4415)$ to $5S$ gives $\mu=0.113$ GeV. Screening estimates and model rankings therefore depend on calibration and Hamiltonian conventions as well as on the scored levels. These results establish neither model probabilities nor a unique QCD screening scale.}


\maketitle

\section{Introduction}\label{sec:introduction}
Potential models provide an economical description of heavy-quarkonium spectroscopy. The Cornell form of Eichten et al.~\cite{ref1,ref2}, $V(r)=-\kappa/r+br$ with $\kappa=4\alpha_s/3$, combines an effective Coulomb term with linear confinement and has been widely used to describe low-lying charmonium and bottomonium levels~\cite{ref3,ref4,ref5,ref6}. The linear rise, however, cannot continue indefinitely: at hadronic separations the flux tube can break through light-quark pair creation, and the static energy saturates; this mechanism has been resolved directly in lattice QCD with dynamical light and strange quarks~\cite{ref13}. Screened potentials that implement this saturation have been studied extensively~\cite{ref7,ref8}, yet how much they improve the spectrum, and for which states, remains unsettled, partly because the excited states most sensitive to screening are also those most affected by other missing physics.

Parameter-error studies already exist. Mateu et al.~\cite{ref12} calibrate the Cornell model, report fitted-parameter correlations, propagate them to masses, and examine levels outside their fit; Radford and Repko~\cite{ref11} also study parameter errors in heavy-quarkonium fits. Correlated errors or extrapolated levels alone are therefore not new contributions. The question addressed here is how a Cornell--screened residual ranking changes when the scored levels, the calibration protocol, and the dependence imposed between model fluctuations are varied explicitly.

\subsection{Aim and scope of the present work}\label{sec:scope}
We separate three questions that a comparison of central masses cannot answer together. First, we reproduce the spectra and trace state-by-state contributions to the sum of squared mass residuals (SSR). Second, we propagate a declared local parameter-sensitivity distribution and determine how its comparison summaries depend on the pairing of the two models. Third, we refit both confinement forms on identical calibration sets, with identical common-parameter freedom and numerical conventions, and assess levels excluded from these new calibrations. These are retrospective tests because the experimental levels and earlier calculations were already known; they are not blinded validation.

The specific contribution is a controlled examination of the stability of a confinement ranking. The exact empirical bounds on the fraction of negative SSR differences separate information contained in the two marginal score distributions from information supplied by their pairing. The matched fits separately expose the effect of unequal calibration histories. Neither construction turns an assumed parameter distribution into a measured model probability.

The calculation is nonrelativistic and single-channel. Its phenomenological spin coefficients and decay prescriptions are stated explicitly. The baseline spectra, spin-dependent radii and central radiative transitions retain their historical calibration and finite-domain conventions. The short-distance $S$-wave observables instead use a separate, regular-origin spin-averaged solution at the same parameter points, with numerical checks reported below. The new matched calibration results are identified separately. The propagated spreads describe local parameter sensitivity, not total theoretical errors from relativistic effects, open-flavour channels or missing current matching. No new interaction or priority claim for uncertainty propagation is proposed.

\subsection{Earlier potential-model calculations}\label{sec:earlier}
Several groups have computed spectra with screened confinement. Li and Chao~\cite{ref7} studied a screened charmonium potential, and Segovia et al.~\cite{ref8} used screened confinement in a constituent-quark model. Complementary unscreened studies include the Cornell discrete-variable-representation calculation of Bhaghyesh~\cite{ref9} and the Cornell-plus-constant treatment of Mony and Dhir~\cite{ref10}. Bokade and Bhaghyesh~\cite{ref14} treated bottomonium with a relativistic screened potential, including decay constants, annihilation and radiative widths. Kaushal and Bhaghyesh~\cite{ref15} studied beauty hadrons with screened confinement and varied individual parameters by 2\% to examine sensitivity. Thus neither a broad list of observables nor screened-parameter sensitivity is new by itself. The present study instead isolates the effects of calibration, state membership and cross-model pairing on the residual ranking.

Section~\ref{sec:theory} sets out the theoretical framework and Section~\ref{sec:numerical} describes the numerical solver and fitting strategy. Cornell model results for masses, decay constants, and radiative widths appear in Sections~\ref{sec:spectrum}--\ref{sec:radiative}. The screened potential scan and state-by-state comparison are given in Section~\ref{sec:screened-analysis}, and the correlated sensitivity analysis in Section~\ref{sec:uq}. Section~\ref{sec:controlled} tests pairing and calibration dependence. Section~\ref{sec:phaseb} extends the radial spectrum through $6S$, compares alternative assignments and examines additional decay channels. Discussion and conclusions follow in Sections~\ref{sec:discussion} and~\ref{sec:conclusion}.

\section{Theoretical framework}\label{sec:theory}
\subsection{Cornell potential}\label{sec:cornell-potential}
The central potential between a quark of mass $m_Q$ and its antiquark takes the Cornell form~\cite{ref1}
\begin{equation}\label{eq:cornell}
 V_C(r)=-\frac{4\alpha_s}{3r}+br,
\end{equation}
where $b$ is the string tension and $\alpha_s$ is an effective Coulomb strength of the potential model. It should not be read as the running QCD coupling evaluated at the quark mass: perturbative $\alpha_s$ at the charm scale is substantially smaller than the value fitted here. The larger effective value is standard in nonrelativistic potential models, where it absorbs short-distance physics the model does not resolve, and we keep the phenomenological convention. The reduced-mass Schr\"odinger equation for the radial wavefunction $u_{nL}(r)=rR_{nL}(r)$ is
\begin{equation}\label{eq:radial}
 \left[-\frac{1}{2\mu_r}\frac{d^2}{dr^2}+\frac{L(L+1)}{2\mu_r r^2}+V_C(r)\right]u_{nL}=E_{nL}u_{nL},
\end{equation}
with reduced mass $\mu_r=m_Q/2$. Throughout, $\mu_r$ denotes the reduced quark mass and $\mu$ the screening mass; both appear in the text but are distinguished by the subscript. For the baseline spectrum the boundary conditions are $u(r_{\min})=u(r_{\max})=0$; the separate regular auxiliary origin solution is specified in Section~\ref{sec:convergence}.

\subsection{Spin-dependent interactions}\label{sec:spin}
The spin-averaged central energy $E_{nL}$ is corrected by effective spin-dependent terms containing short-range one-gluon-exchange contributions and a phenomenological confinement contribution. For $L>0$ triplet states the spin--orbit and tensor operators contribute~\cite{ref16,ref17}
\begin{align}
 V_{LS}(r)&=\frac{1}{m_Q^2}\left(\frac{2\alpha_s}{r^3}-\frac{b}{r}\right)\mathbf L\cdot\mathbf S,\label{eq:spin-orbit}\\
 V_T(r)&=\frac{4\alpha_s}{m_Q^2r^3}\langle S_{12}\rangle/12,\label{eq:tensor}
\end{align}
where $S_{12}=3(\boldsymbol\sigma_1\cdot\hat{\mathbf r})(\boldsymbol\sigma_2\cdot\hat{\mathbf r})-\boldsymbol\sigma_1\cdot\boldsymbol\sigma_2$. Conventions for this operator differ across the literature by overall factors, so we state ours explicitly: in the $|{}^3L_J\rangle$ basis the code evaluates $\langle S_{12}\rangle=-2L/(2L+3)$, $+2$ and $-2(L+1)/(2L-1)$ for $J=L+1$, $L$ and $L-1$, respectively, and zero for $S=0$ or $L=0$. The factor $1/12$ in Eq.~\eqref{eq:tensor} is part of the definition of the normalisation we use. For the scalar confinement contribution to the spin--orbit term, the derivative of $V_C$ enters with a relative minus sign compared to the one-gluon-exchange piece~\cite{ref17}. The confinement coefficient in Eq.~\eqref{eq:spin-orbit} is an effective normalisation rather than the minimal Breit--Fermi value; its origin, its interplay with the fitted multiplier $k_{LS}$, and its consequences for the bottomonium fine structure are set out in Appendix~\ref{app:spinorbit}.

The hyperfine contact interaction for $L=0$ states is regularised by replacing the contact $\delta^{(3)}(\mathbf r)$ with a normalised Gaussian of width $\sigma_g$, giving the smeared potential
\begin{equation}\label{eq:hyperfine}
 V_{\mathrm{HF}}(r)=\frac{32\pi\alpha_s}{9m_Q^2}\left(\frac{\sigma_g}{\sqrt\pi}\right)^3 e^{-\sigma_g^2r^2}\mathbf S_1\cdot\mathbf S_2.
\end{equation}
For $S$ waves this term is included directly in the radial Hamiltonian, so the singlet and triplet radial equations are solved separately rather than applying a first-order shift afterwards. Here $\mathbf S_1\cdot\mathbf S_2=-3/4$ for $S=0$ and $+1/4$ for $S=1$, and $\sigma_g$ is fitted rather than derived, since the smearing stands in for short-distance physics the model does not resolve. We explicitly project this term onto $L=0$. A finite-width Gaussian would otherwise have nonzero matrix elements for $L>0$. Together with first-order spin corrections and a common P-wave radial function, this projection makes $M(h_c)=M_{\mathrm{cog}}(\chi_{cJ})$ within the model. Two additional multipliers, $k_{LS}$ and $k_T$, are applied to the spin--orbit and tensor terms to match the observed $P$-wave fine structure for charmonium; they are set to unity for bottomonium.

\subsection{Screened confinement}\label{sec:screened-potential}
The screened potential~\cite{ref7,ref8} replaces the linear term by
\begin{equation}\label{eq:screened}
 V_{\mathrm{scr}}(r)=-\frac{4\alpha_s}{3r}+\frac{b}{\mu}\left(1-e^{-\mu r}\right),
\end{equation}
which recovers Eq.~\eqref{eq:cornell} when $\mu r\ll1$ and saturates at $b/\mu$ for large $r$. Here $\mu$ is the screening mass of Eq.~\eqref{eq:screened}; the reduced mass is written $\mu_r$. The inverse screening mass sets a phenomenological saturation length; this model does not calculate the coupled-channel string-breaking mechanism or determine that length from lattice QCD. For the spin--orbit interaction, the derivative of the screened confinement term gives $-be^{-\mu r}/r$ in place of $-b/r$, and this modification is implemented in all perturbative spin corrections.

\begin{figure*}[tbp]
\centering
\includegraphics[width=\textwidth]{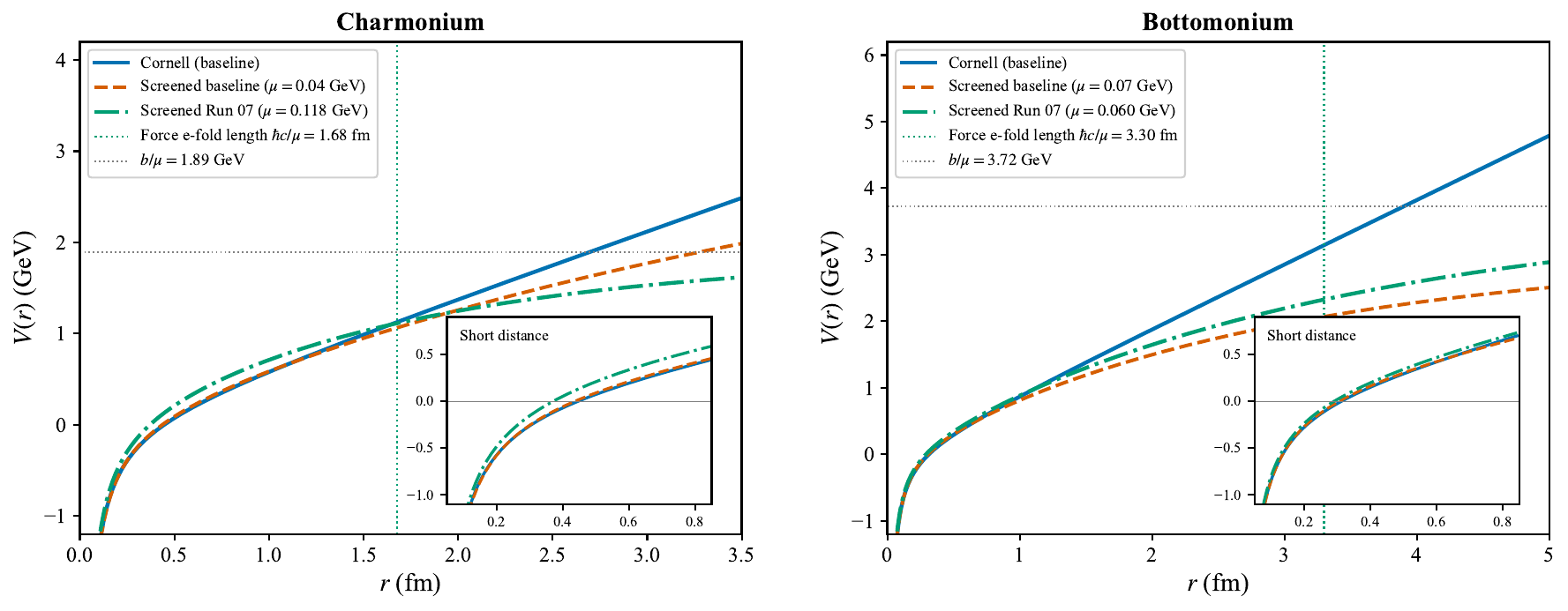}
\caption{Central potentials at the historical Cornell and screened parameters and the shared-tension screened parameters of protocol 07. Dotted lines indicate the protocol 07 confining-force e-folding length and the asymptotic potential $b/\mu$.}\label{fig:potential}
\end{figure*}

Figure~\ref{fig:potential} extends the potentials to 3.5 fm for charmonium and 5 fm for bottomonium. The insets resolve the short-distance Coulomb contribution. The confining force has magnitude $b\exp(-\mu r)$, so its e-folding length is $\hbar c/\mu$ when plotted in fm. Bulava et al.~\cite{ref13} obtained light- and strange-channel crossing distances of 1.224(15) and 1.293(16) fm on their lattice ensemble. These refer to crossings with static two-meson levels, whereas the exponential model has a smooth force at all distances.

\subsection{Decay width formulas}\label{sec:width-formulas}
The leptonic width of vector mesons is given by the van Royen--Weisskopf formula with leading QCD correction~\cite{ref18,ref19,ref20}:
\begin{equation}\label{eq:ee}
 \Gamma_{ee}=\frac{4\alpha^2e_Q^2}{M^2}|R(0)|^2\left(1-\frac{16\alpha_s^{\mathrm{dec}}}{3\pi}\right),
\end{equation}
where $\alpha$ is the electromagnetic fine-structure constant, taken as $1/137.036$; $e_Q$ is the quark electric charge in units of the proton charge ($2/3$ for $c$, $-1/3$ for $b$); $|R(0)|^2\equiv|R_{nL}(0)|^2$ is the squared radial wavefunction at the origin; and $\alpha_s^{\mathrm{dec}}$ is a fixed phenomenological input to the perturbative width correction. No running-coupling evolution is performed in this calculation. The latter is an input, held fixed at $0.36$ for charmonium and $0.22$ for bottomonium rather than fitted, and is not adjusted to the width data in this calculation; the sensitivity of the results to it is discussed in Section~\ref{sec:annihilation}. For pseudoscalar mesons the two-photon width is
\begin{equation}\label{eq:gammagamma}
 \Gamma_{\gamma\gamma}=\frac{12\alpha^2e_Q^4}{M^2}|R(0)|^2\left[1+\frac{\alpha_s^{\mathrm{dec}}}{\pi}\frac{\pi^2-20}{3}\right],
\end{equation}
where the bracketed factor in Eq.~\eqref{eq:gammagamma} is the $\mathcal O(\alpha_s)$ correction~\cite{ref21}. The two-gluon width is
\begin{equation}\label{eq:gg}
 \Gamma_{gg}=\frac{8(\alpha_s^{\mathrm{dec}})^2}{3M^2}|R(0)|^2\left(1+\frac{c_{gg}\alpha_s^{\mathrm{dec}}}{\pi}\right).
\end{equation}
Here $c_{gg}=4.8$ for charmonium and $4.4$ for bottomonium in the adopted NLO prescription~\cite{ref21,ref32}. At $\alpha_s^{\mathrm{dec}}=0.36$ the NLO correction to Eq.~\eqref{eq:gg} amounts to $+55\%$. With the regular auxiliary origin amplitude, the leading-order $\eta_c$ gluonic width already exceeds its measured total width, and the NLO term increases that discrepancy. Both orders therefore fail this consistency test within the retained prescription, as quantified in Section~\ref{sec:annihilation}.

The common leading-order decay-constant estimate is related to $|R(0)|^2$ through
\begin{equation}\label{eq:decay-constant}
 f^2=\frac{3|R(0)|^2}{\pi M}.
\end{equation}
For vector states we use $f_{\rm LO}$ from Eq.~\eqref{eq:decay-constant} and define $f_V=f_{\rm LO}\sqrt{1-16\alpha_s^{\mathrm{dec}}/(3\pi)}$, consistently with Eq.~\eqref{eq:ee}. This square-root prescription follows the retained NLO width and includes no independent higher-order matching. It is not an axial-current matching factor and is not applied to pseudoscalar decay constants in the reported comparisons~\cite{ref20}.

Electric-dipole (E1) and magnetic-dipole (M1) radiative transition widths are computed following the standard nonrelativistic expressions~\cite{ref17,ref22}:
\begin{align}
 \Gamma_{\mathrm{E1}}&=\frac43\alpha e_Q^2\omega^3 C_{if}|\langle f|r|i\rangle|^2\frac{E_f}{M_i},\label{eq:e1}\\
 \Gamma_{\mathrm{M1}}&=\frac43\alpha\left(\frac{e_Q}{m_Q}\right)^2\omega^3 A_{if}|\langle f|j_0(\omega r/2)|i\rangle|^2\frac{E_f}{M_i},\label{eq:m1}
\end{align}
where $\omega=(M_i^2-M_f^2)/(2M_i)$, $E_f=(M_i^2+M_f^2)/(2M_i)$, and $j_0(x)=\sin x/x$. For M1 transitions $L_i=L_f=L$, the quark spin changes by one, and $A_{if}=(2J_f+1)/(2L+1)$. Thus an S-wave singlet-to-triplet transition carries a factor of three, while the reverse carries unity. The angular coefficient is evaluated in the standard $6j$ form
\begin{equation}\label{eq:e1-angular}
 C_{if}=\max(L_i,L_f)(2J_f+1)\begin{Bmatrix}L_f&J_f&S\\J_i&L_i&1\end{Bmatrix}^2,
\end{equation}
where $C_{if}$ in Eq.~\eqref{eq:e1-angular} vanishes unless the initial and final spins agree, $S_i=S_f=S$; the factor $E_f/M_i$ in Eqs.~\eqref{eq:e1}--\eqref{eq:m1} is the final-state recoil correction.

\section{Numerical method and parameter determination}\label{sec:numerical}
\subsection{Radial equation solver}\label{sec:solver}
For the baseline spectra we solve the radial eigenvalue problem in Eq.~\eqref{eq:radial} on the interval $[r_{\min},r_{\max}]$ with boundary conditions $u(r_{\min})=u(r_{\max})=0$. We use quadratic finite elements with a maximum element length of $5\times10^{-3}\,\mathrm{GeV}^{-1}$ and double-precision arithmetic. The four lowest eigenpairs ($n_{\max}=4$) are retained per $(L,s)$ channel.

The mesh parameter is specified explicitly because the Coulomb core is sensitive to discretisation. The frozen production spectra and ensembles use this finite-element setting; the independent finite-difference tests below use a different, explicitly stated mesh. Mesh-test procedures exist in the source code, but the full mesh-sweep logs of the production solver were not retained, so no quantitative automatic-mesh or finite-element plateau claim is used here.

The historical spectral inner boundary is $r_{\min}=10^{-3}\,\mathrm{GeV}^{-1}$, a finite-radius Dirichlet wall whose residual effect is quantified below. This wall is a numerical convention of the calibrated spectrum, not the regular-origin boundary used for the auxiliary $S$-wave amplitude. The outer boundary is $r_{\max}=22\,\mathrm{GeV}^{-1}$ ($\approx4.3\,\mathrm{fm}$) for charmonium and $18\,\mathrm{GeV}^{-1}$ for bottomonium. For $L>0$, spin--orbit and tensor corrections are evaluated as first-order integrals over the normalised wavefunctions. The screened-spectrum and correlated-propagation codes start those integrals at $r_{\mathrm{spin}}=0.02\,\mathrm{GeV}^{-1}$ to suppress numerical noise from the $1/r^3$ terms. The frozen central Cornell spectrum predates that convention and starts them at $r_{\min}$; repeating its integrals with $r_{\mathrm{spin}}=0.02$ shifts any reported $1P$ mass by at most $0.030\,\mathrm{MeV}$ (and higher-$L$ masses by less), which is negligible on the precision and uncertainty scales quoted here.

We evaluate the radial integrals by adaptive quadrature. For wavefunction normalisation and spin corrections, the baseline Cornell calculation allows up to 25 levels of subdivision. The screened calculation uses globally adaptive quadrature in double precision with up to 40 levels and absolute error targets of $10^{-8}$ for normalisation and $10^{-6}$ for spin corrections. For the E1 and M1 overlaps, the absolute and relative error targets are both $10^{-8}$, with up to 30 levels. The parameter-propagation runs use up to 30 levels and an absolute error target of $10^{-6}$ for normalisation, spin corrections and radii. The exported ensembles were checked for missing or nonfinite observables; none remains in the authoritative files.

\subsection{Discretisation and convergence tests}\label{sec:convergence}
The numerical sensitivity is assessed with an independent second-order finite-difference implementation of Eq.~\eqref{eq:radial} on a uniform grid of $N$ interior points, which allows the mesh spacing, the inner cut and the box size to be varied one at a time. Convergence of this implementation and its agreement with the archived finite-element outputs are separate checks; neither supplies a rigorous error bound for every archived finite-element observable. Table~\ref{tab:convergence} collects the results for the Cornell $S$-wave channel. The convergence criterion adopted for that solver is a change of less than $1\,\mathrm{keV}$ in the retained eigenvalues on doubling $N$.

The eigenvalues converge at the expected $\mathcal O(h^2)$ rate and meet that criterion once $N\gtrsim16384$, for both the ground state and the most weakly bound state retained. Moving the inner cut from $10^{-3}$ to $10^{-5}\,\mathrm{GeV}^{-1}$ shifts the charmonium $1S$ level by $1.3\,\mathrm{MeV}$ and the $4S$ level by $0.4\,\mathrm{MeV}$, whereas a cut as coarse as $10^{-2}\,\mathrm{GeV}^{-1}$ costs $11.3\,\mathrm{MeV}$. The adopted cut retains a measurable finite-boundary effect. Its $1.3\,\mathrm{MeV}$ residual shift is below, but not negligible relative to, the narrowest propagated mass spread at the 10 MeV production reference scale, $4.1\,\mathrm{MeV}$. The box size is likewise not a limiting factor: for charmonium the $4S$ eigenvalue is converged to better than $0.02\,\mathrm{MeV}$ already at $r_{\max}=16\,\mathrm{GeV}^{-1}$, so the adopted value of $22\,\mathrm{GeV}^{-1}$ leaves a comfortable margin.

Bottomonium was checked in the same way. It is the more demanding case, because its wavefunction is concentrated where the Coulomb term is largest, and its inner-cut sensitivity is accordingly larger: relative to the adopted $r_{\min}=10^{-3}\,\mathrm{GeV}^{-1}$, the $\eta_b(1S)$ eigenvalue moves by $+21.8\,\mathrm{MeV}$ at a cut of $10^{-2}\,\mathrm{GeV}^{-1}$ and by only $-2.7\,\mathrm{MeV}$ at $10^{-5}\,\mathrm{GeV}^{-1}$, with the $4S$ level moving by $+5.9$ and $-0.7\,\mathrm{MeV}$. These shifts quantify a residual finite-boundary systematic in the retained bottomonium spectrum. The $b\bar b$ box size is less critical than the charmonium one: because the $b\bar b$ wavefunctions are more compact, the $4S$ eigenvalue is already converged to better than $0.01\,\mathrm{MeV}$ at $r_{\max}=10\,\mathrm{GeV}^{-1}$, compared with the adopted $18\,\mathrm{GeV}^{-1}$.

A fresh second-order finite-difference calculation at the same frozen parameter points reproduces all 288 central mass values from both systems and potentials within $0.0033\,\mathrm{MeV}$. The largest difference is $0.00321\,\mathrm{MeV}$ for the screened bottomonium $2{}^3P_0$ state. This comparison separates solver agreement at fixed parameters and boundaries from shifts caused by refitting or changing the inner cut.

The inner-cut dependence in Table~\ref{tab:convergence} is distinct from the much smaller same-boundary solver difference. Neither is included in the Hessian-propagated bands of Section~\ref{sec:uq}. The independent solver and cutoff tests support numerical consistency within the specified finite-domain model; they do not validate its omitted relativistic or coupled-channel physics.

The numerical boundary condition must respect the regular solution of the radial bound-state problem~\cite{ref23}. For the origin amplitude we solve a separate auxiliary $S$-wave problem with the spin-averaged Cornell potential, omitting the hyperfine term and imposing the regular boundary $u(0)=u(r_{\max})=0$. This common radial function is used for the singlet and triplet short-distance observables; it is an approximation, not the spin-dependent solution used for their physical masses and radii. The latter retain $r_{\min}=10^{-3}\,\mathrm{GeV}^{-1}$, and the appropriate singlet or triplet mass enters each decay denominator. All fitted parameter centres and archived mass-sensitivity covariances remain those of the historical spectral convention. The regular-origin calculation is not a new global spectral refit and does not remove its finite-cutoff systematic.

The auxiliary equation is discretised by the central second-difference operator on $N=8192$ interior points, $r_i=ih$ with $h=r_{\max}/(N+1)$, using the same outer radii as above. The tridiagonal matrix has diagonal $2/(m_Qh^2)+V_C(r_i)$ and adjacent entries $-1/(m_Qh^2)$. Its lowest four eigenpairs are obtained with \texttt{scipy.linalg.eigh\_tridiagonal}~\cite{ref34}, the \texttt{stebz} driver and absolute eigenvalue tolerance $10^{-12}\,\mathrm{GeV}$. The eigenvectors are normalised by $h\sum_i|u_i|^2=1$, the full trapezoidal rule including both zero endpoints.

The extraction respects the Coulomb cusp by matching $u(r_i)/r_i$ to $A\sum_{j=0}^{12}c_jr_i^j$ at native grid points in $0.02\leq r\leq0.12\,\mathrm{GeV}^{-1}$. The series coefficients follow from the radial equation:
\begin{equation}\label{eq:cusp-series}
\begin{aligned}
 c_0&=1,\qquad c_1=-\frac{m_Q\kappa}{2},\qquad c_{-1}=0,\\
 c_{j+2}&=\frac{m_Q[-\kappa c_{j+1}-E c_j+b c_{j-1}]}{(j+2)(j+3)},
 \qquad j\geq0 .
\end{aligned}
\end{equation}
With the coefficients fixed by Eq.~\eqref{eq:cusp-series}, only the amplitude $A$ is fitted, by unweighted least squares, and $|R(0)|^2=A^2$. An unconstrained polynomial extrapolation from a positive-radius Dirichlet wall is not used: such a wall changes the local solution and is not repaired merely by extrapolating $u/r$ to zero.

For the four retained auxiliary levels in both systems, increasing $N$ from 8192 to 65536 changes $|R(0)|^2$ by at most $8.5\times10^{-6}$ relatively. At $N=65536$, changing the series order among 8, 10 and 12 gives relative differences below $5\times10^{-13}$; changing the matching window among $[0.01,0.10]$, $[0.02,0.12]$, $[0.02,0.20]$ and $[0.04,0.20]\,\mathrm{GeV}^{-1}$ gives differences below $5.6\times10^{-9}$. These last tests assess the extraction procedure at a fixed fine grid, not its total error. An independent integral check, $|R(0)|^2=m_Q\int_0^{r_{\max}}|u|^2 V_C'(r)\,dr+|u'(r_{\max})|^2$, agrees within $6.1\times10^{-8}$ relatively at that grid. Pure-Coulomb ground-state checks in enlarged boxes give relative origin errors below $2.3\times10^{-7}$. These tests validate the stated auxiliary $S$-wave calculation only; they do not establish accuracy for $P$-wave derivatives, radiative overlaps or omitted physical effects.
\begin{table*}[t]
\centering
\caption{Convergence of the Cornell spin-singlet S-wave eigenvalues from an independent second-order uniform-grid finite-difference solver. Upper block: absolute deviation from the $N=65536$ result in keV at $r_{\min}=10^{-3}$ GeV$^{-1}$. Middle block: shifts in MeV when the inner cut is varied at $N=32768$, relative to $10^{-3}$ GeV$^{-1}$. Lower block: shifts in the $4S$ level in MeV when the box size is varied at $N=32768$, relative to the adopted endpoints (22 GeV$^{-1}$ for $c\bar c$ and 18 GeV$^{-1}$ for $b\bar b$). Every entry was recomputed at the frozen parameters.}
\label{tab:convergence}
\small
\setlength{\tabcolsep}{4pt}
\begin{tabular}{lrrrr}
\toprule
$N$ & $c\bar c\;(1S)$ & $c\bar c\;(4S)$ & $b\bar b\;(1S)$ & $b\bar b\;(4S)$ \\
\midrule
512    & 0.2  & 157.0 & 45.1 & 243.4 \\
1024   & 5.2  & 40.9  & 5.5  & 65.3 \\
2048   & 3.3  & 10.8  & 7.5  & 17.9 \\
4096   & 1.4  & 2.9   & 3.8  & 5.0 \\
8192   & 0.5  & 0.8   & 1.4  & 1.3 \\
16384  & 0.2  & 0.2   & 0.4  & 0.3 \\
32768  & $<0.1$ & $<0.1$ & 0.1 & 0.1 \\
\midrule
\multicolumn{5}{l}{\textit{Inner cut} $r_\mathrm{min}$ (GeV$^{-1}$):
$\Delta E$ (MeV)}\\
& \multicolumn{2}{c}{$c\bar{c}$} & \multicolumn{2}{c}{$b\bar{b}$}\\
\cmidrule(lr){2-3}\cmidrule(lr){4-5}
$r_\mathrm{min}$ & $1S$ & $4S$ & $1S$ & $4S$ \\
\midrule
$10^{-2}$        & $+11.28$ & $+3.47$ & $+21.79$ & $+5.86$ \\
$3\times10^{-3}$ & $+2.60$  & $+0.79$ & $+5.19$  & $+1.37$ \\
$10^{-3}$        & 0 (adopted) & 0    & 0 (adopted) & 0 \\
$10^{-4}$        & $-1.19$  & $-0.36$ & $-2.42$ & $-0.63$ \\
$10^{-5}$        & $-1.31$  & $-0.40$ & $-2.67$ & $-0.70$ \\
\midrule
\multicolumn{5}{l}{\textit{Box size} $r_\mathrm{max}$ (GeV$^{-1}$):
$\Delta E_{4S}$ (MeV)}\\
\midrule
12 & \multicolumn{2}{c}{$+14.84$ ($c\bar{c}$)} & \multicolumn{2}{c}{$<0.001$ ($b\bar{b}$)} \\
14 & \multicolumn{2}{c}{$+0.78$} & \multicolumn{2}{c}{$<0.001$} \\
16 & \multicolumn{2}{c}{$+0.02$} & \multicolumn{2}{c}{$<0.001$} \\
18 & \multicolumn{2}{c}{$<0.01$} & \multicolumn{2}{c}{0 (adopted)} \\
22 & \multicolumn{2}{c}{0 (adopted)} & \multicolumn{2}{c}{$<0.001$} \\
30 & \multicolumn{2}{c}{$<0.001$} & \multicolumn{2}{c}{$<0.001$} \\
\bottomrule
\end{tabular}

\end{table*}


\subsection{Cornell parameter determination}\label{sec:cornell-parameters}
The Cornell model has four central parameters $\{m_Q,\alpha_s,b,\sigma_g\}$ per system, with two additional phenomenological multipliers $k_{LS}$ and $k_T$ that are active only for charmonium (set to unity for bottomonium). The two systems are treated differently, and this must be stated plainly because it bears on how the model comparison of Section~\ref{sec:screened-analysis} may be read. For the charmonium baseline we do not refit; the new common-data refits are reported separately in Section~\ref{sec:matched-calibration}. The central set $\{m_c,\alpha_s,b,\sigma_g\}=\{1.4794\,\mathrm{GeV},0.5461,0.1425\,\mathrm{GeV}^2,1.0946\,\mathrm{GeV}\}$ is the nonrelativistic set of Barnes, Godfrey and Swanson~\cite{ref17} and is adopted here unchanged. The charmonium Cornell baseline is therefore fixed externally to the present analysis, while the charmonium spin multipliers are calibrated in this work. External adoption does not make the benchmark an independent validation set. The bottomonium set has no such external anchor: its four central parameters were determined here by minimising the SSR relative to PDG masses~\cite{ref24} over the seven-state set listed in the Hessian column of Table~\ref{tab:statesets}: $\eta_b(1S)$, $\Upsilon(1S)$, all three $\chi_{bJ}(1P)$ levels, $\Upsilon(2S)$ and $\Upsilon(3S)$. The refit uses an unweighted residual sum; the weighted Hessian objective subsequently defines a separate local sensitivity construction.

The multipliers $k_{LS}=1.35$ and $k_T=1.30$ for charmonium are fitted in the present work to match the observed $\chi_{c1}-\chi_{c0}$ and $\chi_{c2}-\chi_{c0}$ splittings; they allow an empirical adjustment of the spin--orbit and tensor strengths, without identifying which omitted interaction accounts for that adjustment. The resulting $P$-wave fine structure is not a parameter-free prediction. Final parameter values are listed in Table~\ref{tab:params}.
\begin{table*}[t]
\centering
\caption{Cornell and screened model parameters. The quark mass $m_Q$ and smearing width $\sigma_g$ are held at their Cornell values in the screened calculation. The decay coupling $\alpha_s^{\rm dec}$ enters the annihilation-width and decay-constant correction factors; it does not multiply the leading E1 or M1 electromagnetic transition formulas.}
\label{tab:params}
\small
\setlength{\tabcolsep}{4pt}
\begin{tabular}{lrrrrl}
\toprule
Parameter & Cornell CC & Cornell BB & Screened CC & Screened BB & Unit \\
\midrule
$m_Q$ & 1.4794 & 4.7513 & 1.4794\textsuperscript{$\dagger$}
       & 4.7513\textsuperscript{$\dagger$} & GeV \\
$\alpha_s$ & 0.5461 & 0.3575 & 0.5597 & 0.3642 & --- \\
$b$   & 0.1425 & 0.1897 & 0.1598 & 0.2129 & GeV$^2$ \\
$\sigma_g$ & 1.0946 & 3.0209 & 1.0946\textsuperscript{$\dagger$}
            & 3.0209\textsuperscript{$\dagger$} & GeV \\
$\mu$ & --- & --- & 0.04 & 0.07 & GeV \\
$k_{LS}$ & 1.35 & 1.0 & 1.35 & 1.0 & --- \\
$k_T$    & 1.30 & 1.0 & 1.30 & 1.0 & --- \\
$\alpha_s^\mathrm{dec}$ & 0.36 & 0.22 & 0.36 & 0.22 & --- \\
$r_\mathrm{max}$ & 22 & 18 & 22 & 18 & GeV$^{-1}$ \\
\bottomrule
\end{tabular}
\par\smallskip\begin{minipage}{\linewidth}\footnotesize CC: charmonium; BB: bottomonium; $\dagger$: fixed at the Cornell value.\end{minipage}
\end{table*}


\subsection{Which states are used where}\label{sec:state-sets}
Several different state sets appear in this paper. They overlap without being nested, which makes them easy to confuse, so Table~\ref{tab:statesets} lists them explicitly.

The \emph{anchor set} is the four states per system listed in the first column of Table~\ref{tab:statesets}. It is refitted at each grid point of $\mu$ in the screened calculation, with only $\{\alpha_s,b_{\mathrm{scr}}\}$ floating. The bottomonium Cornell refit instead uses the seven-state set identified above. The charmonium Cornell parameters are adopted from Ref.~\cite{ref17} and were not fitted in the historical baseline calibration, so for charmonium the anchor column refers to the screened refit only. The \emph{benchmark set} is the nine states per system tabulated in Tables~\ref{tab:cc_masses} and~\ref{tab:bb_masses}, and supplies the baseline reporting scores in Sections~\ref{sec:spectrum}--\ref{sec:uq}; the new matched calibrations and their assessment sets are defined separately in Section~\ref{sec:controlled}. The \emph{comparison set} is the broader list used to select $\mu$: nine charmonium and ten bottomonium levels, using the explicitly selected memberships shown in Table~\ref{tab:statesets}. It is not the set of every experimentally listed level predicted by the model. It contains levels outside the four-anchor refit, but their use to select $\mu$ makes them selection data rather than held-out validation data. The bottomonium comparison set is the larger of the two by one state: $\Upsilon(4S)$ enters the $\mu$ selection but not the nine-state benchmark set of Table~\ref{tab:bb_masses}, so the RMS deviations and SSR values quoted in Sections~\ref{sec:spectrum} and~\ref{sec:screened-analysis} are computed without it. For charmonium the two lists are the same size but not the same states: $\psi(1{}^3D_1)$ enters only the comparison set, and $\psi(3S)$ only the nine-state benchmark set of Table~\ref{tab:cc_masses}. The \emph{Hessian fit set} enters the $\chi^2$ curvature of Section~\ref{sec:uq}, and so fixes the parameter widths; it is also the set over which the fit-set SSR distribution of Section~\ref{sec:uq} is computed. Levels outside these lists are outputs outside the stated calibration and selection sets; historical parameter choices do not make them blinded tests.

$\psi(3S)$ requires a note. It is the state screening improves most and appears only in the benchmark set: it enters neither the parameter determination nor the $\mu$ selection, so its improvement is an out-of-fit prediction but contributes to the headline benchmark SSR. Throughout, the $\psi(3S)$ label denotes the third $1^{--}$ radial level of the model, which we compare with the $\psi(4040)$; the identification is conventional rather than established. The $1{}^3D_1$ charmonium level enters the comparison set only; its correspondence to the experimental state is subject to configuration mixing.
\begin{table*}[t]
\centering
\caption{State sets used for screening-mass selection and reporting. The eight low-lying charmonium states are $\eta_c(1S)$, $J/\psi$, $h_c(1P)$, $\chi_{c0,c1,c2}(1P)$, $\eta_c(2S)$ and $\psi(2S)$. The nine low-lying bottomonium states are their bottomonium analogues with $\Upsilon(3S)$ added. The four-state anchor sets are used for the screened refits. The charmonium Cornell central parameters are adopted externally; the bottomonium Cornell refit uses the seven states listed in its Hessian column. The benchmark set is a reporting set and is not the set used for an SSR minimisation.}
\label{tab:statesets}
\small
\setlength{\tabcolsep}{4pt}
\begin{tabular}{p{0.14\textwidth}p{0.19\textwidth}p{0.19\textwidth}p{0.19\textwidth}p{0.19\textwidth}}
\toprule
System & Anchor & Benchmark & Comparison & Hessian \\
\midrule
Charmonium & $\eta_c(1S)$, $J/\psi$, $\chi_{c1}(1P)$, $\psi(2S)$ & Eight low-lying states plus $\psi(3S)$ & Eight low-lying states plus $\psi(1^3D_1)$ & Eight low-lying states \\
Bottomonium & $\eta_b(1S)$, $\Upsilon(1S)$, $\chi_{b1}(1P)$, $\Upsilon(2S)$ & Nine low-lying states & Benchmark set plus $\Upsilon(4S)$ & Benchmark set without $h_b(1P),\eta_b(2S)$ \\
\bottomrule
\end{tabular}

\end{table*}


\subsection{Screened potential fitting strategy}\label{sec:screened-fit}
A five-parameter screened fit can be weakly determined because changes in $\mu$, $\alpha_s$ and $b$ can compensate each other over the radial support of the anchor states. The ground states are compact, but the $2S$ anchor is more extended, especially for charmonium; the anchor set therefore probes a range of radii. An exploratory five-parameter fit approaches the lower bound $\mu\simeq10^{-3}\,\mathrm{GeV}$. This bound-seeking outcome depends on the chosen objective and regularisation and is not a measurement of a screening length.

Two properties of that five-parameter fit should be stated, because they bear on how much weight the $\mu\to0$ result can carry. First, it is underdetermined: five parameters $\{m_Q,\alpha_s,b,\sigma_g,\mu\}$ are varied against four anchor states per system, so the objective alone does not fix a unique minimum. Second, to make the problem well posed we add a weak Gaussian regularisation to the objective,
\begin{equation}\label{eq:regularisation}
 \mathcal P(\boldsymbol\theta)=w\sum_i\left(\frac{\theta_i-\theta_i^{(0)}}{\Delta_i}\right)^2,
\end{equation}
with $w=5\,\mathrm{MeV}^2$, which gives $\mathcal P$ the same units as the SSR so that the total objective $\mathrm{SSR}+\mathcal P$ is in $\mathrm{MeV}^2$, and widths $\Delta=\{0.15\,\mathrm{GeV},0.20,0.08\,\mathrm{GeV}^2,0.50\,\mathrm{GeV},0.06\,\mathrm{GeV}\}$ about a starting point $\boldsymbol\theta^{(0)}$ taken near the Cornell values with $\mu^{(0)}=0.020\,\mathrm{GeV}$. The penalty in Eq.~\eqref{eq:regularisation} contributes about $2\,\mathrm{MeV}^2$ to a total objective of $3.8\,\mathrm{MeV}^2$ for charmonium, so it is substantial rather than negligible. The exploratory penalised fit is not used as evidence for a measured screening mass. The baseline screened parameters used in Sections~\ref{sec:spectrum}--\ref{sec:uq} come from the fixed-$\mu$ grid scan described next. The independent matched fits in Section~\ref{sec:controlled} use a different, fully specified calibration.

To circumvent this, we fix $m_Q$ and $\sigma_g$ at their Cornell values and scan $\mu$ over a fixed grid, refitting only $\{\alpha_s,b_{\mathrm{scr}}\}$ at each grid point. The four states refitted at each grid point are the anchor set of Table~\ref{tab:statesets}: the two ground-state $S$ waves, $\chi_{c1}(1P)$ or $\chi_{b1}(1P)$, and the first radial excitation. The last of these, $\psi(2S)$ or $\Upsilon(2S)$, is the one that carries information about screening, because it has $\langle r\rangle\sim0.5$--$1.0\,\mathrm{fm}$ where screening effects are physically appreciable and where the Cornell model underestimates the mass by $13.8$ and $11.8\,\mathrm{MeV}$, respectively.

For each fixed $\mu$, the two-parameter minimisation uses a coarse grid scan ($8\times7$ points) followed by 100 Nelder--Mead simplex iterations~\cite{ref35}. An independent five-start check at the selected points reproduces the fitted parameters within $0.004\%$. The best $\mu$ is selected by minimising the total SSR over a broader comparison set. Because $\mu$ is chosen on a discrete grid and not by a continuous fit, no uncertainty is attached to it; the consequences of this are taken up in Section~\ref{sec:uq}.

\section{Baseline Cornell spectrum}\label{sec:spectrum}
\subsection{Charmonium}\label{sec:charmonium}
\begin{figure*}[t]
\centering
\includegraphics[width=0.94\textwidth]{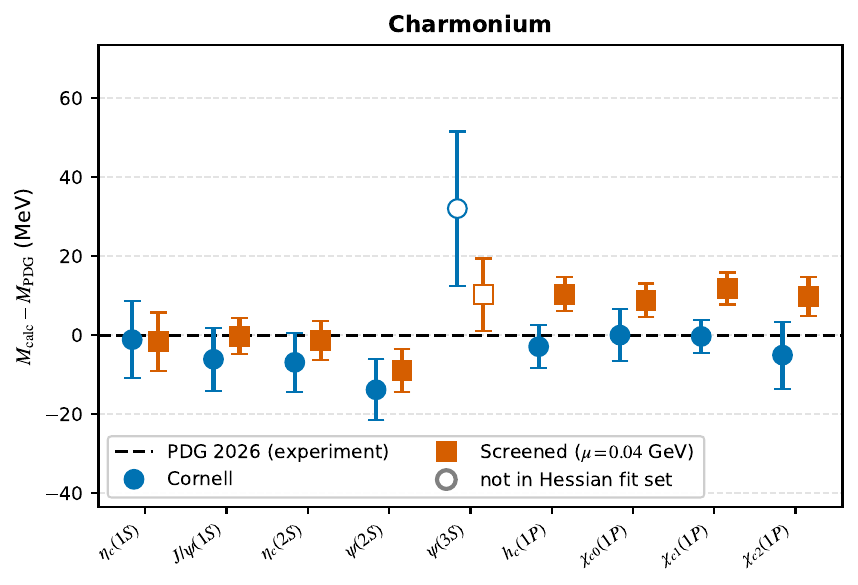}
\caption{Signed mass deviations for the nine charmonium benchmark states relative to the adopted PDG 2026 reference masses, including $M_{\psi(4040)}=4.040$ GeV. Points are the central-spectrum predictions, and error bars are the state-specific sample standard deviations of the corresponding $N=1000$ full-covariance marginal ensembles. Open symbols identify $\psi(3S)$, which is absent from the Hessian fit set; its propagated uncertainty is nevertheless shown. These conditional sensitivity spreads are not experimental or frequentist confidence intervals}
\label{fig:cc_deviation}
\end{figure*}

Cornell charmonium masses are listed in Table~\ref{tab:cc_masses} alongside PDG 2026 values~\cite{ref24}; Fig.~\ref{fig:cc_deviation} shows the signed deviations. $\eta_c(1S)$ comes out $1.1\,\mathrm{MeV}$ from experiment. All four $1P$ states are within $6\,\mathrm{MeV}$ of PDG, with $\chi_{c0}(1P)$ landing on the PDG value and $\chi_{c1}(1P)$ $0.3\,\mathrm{MeV}$ below it. Numerically, the centre of gravity of the $\chi_{cJ}(1P)$ multiplet coincides with $M(h_c)$ to better than $0.1\,\mathrm{MeV}$, as expected from the construction of Eq.~\eqref{eq:hyperfine}; this is a check on the implementation rather than a prediction.

The excited $S$-wave states show larger deviations. $\eta_c(2S)$ misses the PDG value by $6.9\,\mathrm{MeV}$ and $\psi(2S)$ by $13.8\,\mathrm{MeV}$, both below experiment. Deficits near open-charm thresholds are a familiar signature of single-channel models and may be affected by omitted $D\bar D$ coupled-channel mixing~\cite{ref17,ref25}. The third S-wave level is different: $\psi(3S)$ overshoots by $32.0\,\mathrm{MeV}$. This sign reversal suggests that a fit anchored on low-lying states does not extrapolate well once threshold effects become important.
\begin{table*}[t]
\centering
\caption{Charmonium central masses and residuals relative to the adopted PDG reference values~\cite{ref24}. Masses are in GeV; $\delta_C$ and $\delta_S$ are calculated minus reference masses in MeV. Residuals are calculated before rounding the masses.}
\label{tab:cc_masses}
\small
\setlength{\tabcolsep}{4pt}
\begin{tabular}{llrrrrr}
\toprule
State & $J^{PC}$ & Cornell & Screened & Reference & $\delta_C$ & $\delta_S$ \\
\midrule
$\eta_c(1S)$     & $0^{-+}$ & 2.9830 & 2.9824 & 2.9841 & $-1.1$ & $-1.7$ \\
$J/\psi(1S)$     & $1^{--}$ & 3.0908 & 3.0967 & 3.0969 & $-6.1$ & $-0.2$ \\
$h_c(1P)$        & $1^{+-}$ & 3.5225 & 3.5357 & 3.5254 & $-2.9$ & $+10.3$ \\
$\chi_{c0}(1P)$  & $0^{++}$ & 3.4155 & 3.4243 & 3.4155 & $+0.0$ & $+8.8$ \\
$\chi_{c1}(1P)$  & $1^{++}$ & 3.5104 & 3.5225 & 3.5107 & $-0.3$ & $+11.8$ \\
$\chi_{c2}(1P)$  & $2^{++}$ & 3.5511 & 3.5659 & 3.5562 & $-5.0$ & $+9.8$ \\
$\eta_c(2S)$     & $0^{-+}$ & 3.6309 & 3.6365 & 3.6378 & $-6.9$ & $-1.3$ \\
$\psi(2S)$       & $1^{--}$ & 3.6723 & 3.6772 & 3.6861 & $-13.8$ & $-8.9$ \\
$\psi(3S)$       & $1^{--}$ & 4.0720 & 4.0503 & 4.0400 & $+32.0$ & $+10.3$ \\
\bottomrule
\end{tabular}

\end{table*}

\subsection{Bottomonium}\label{sec:bottomonium}
\begin{figure*}[t]
\centering
\includegraphics[width=0.94\textwidth]{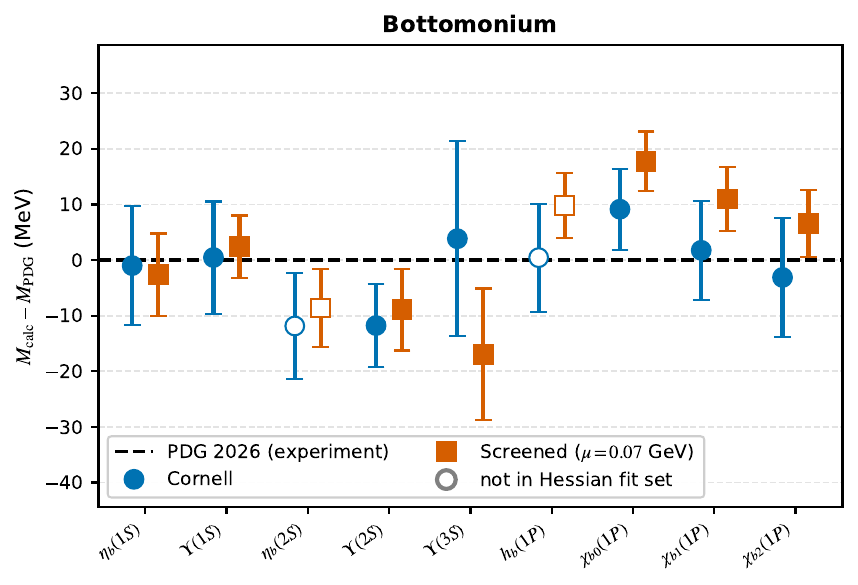}
\caption{Signed mass deviations for the nine bottomonium benchmark states, with the screened calculation conditional on $\mu=0.07$ GeV. Points use the central spectra and error bars show the state-specific sample standard deviations of the corresponding $N=1000$ full-covariance marginal ensembles. Open symbols mark $h_b(1P)$ and $\eta_b(2S)$, which are absent from the Hessian fit set. The tentative $\eta_b(2S)$ listing value is retained as a reference}
\label{fig:bb_deviation}
\end{figure*}

Bottomonium results are collected in Table~\ref{tab:bb_masses} and Fig.~\ref{fig:bb_deviation}. $\eta_b(1S)$ is reproduced to $1.0\,\mathrm{MeV}$ and $\Upsilon(1S)$ to $0.5\,\mathrm{MeV}$, which is expected since both were included in the seven-state Cornell refit. The $1P$ multiplet is reproduced to better than $10\,\mathrm{MeV}$, but not uniformly: $\chi_{b0}(1P)$ is $9.1\,\mathrm{MeV}$ high while $\chi_{b2}(1P)$ is $3.1\,\mathrm{MeV}$ low, so the multiplet is compressed relative to experiment. We did not tune $k_{LS}$ or $k_T$ for bottomonium, which accounts for part of that compression. The largest discrepancies are the $2S$ levels, $\eta_b(2S)$ and $\Upsilon(2S)$ both at $-11.8\,\mathrm{MeV}$, and it is primarily the excited $S$ waves that motivate the screened-potential analysis.
\begin{table*}[t]
\centering
\caption{Bottomonium central masses and residuals relative to the adopted PDG reference values~\cite{ref24}. Masses are in GeV; $\delta_C$ and $\delta_S$ are calculated minus reference masses in MeV. Residuals are calculated before rounding the masses.}
\label{tab:bb_masses}
\small
\setlength{\tabcolsep}{4pt}
\begin{tabular}{llrrrrr}
\toprule
State & $J^{PC}$ & Cornell & Screened & Reference & $\delta_C$ & $\delta_S$ \\
\midrule
$\eta_b(1S)$     & $0^{-+}$ & 9.3977 & 9.3961 & 9.3987 & $-1.0$ & $-2.6$ \\
$\Upsilon(1S)$   & $1^{--}$ & 9.4609 & 9.4628 & 9.4604 & $+0.5$ & $+2.4$ \\
$h_b(1P)$        & $1^{+-}$ & 9.8997 & 9.9092 & 9.8993 & $+0.4$ & $+9.9$ \\
$\chi_{b0}(1P)$  & $0^{++}$ & 9.8686 & 9.8772 & 9.8594 & $+9.1$ & $+17.8$ \\
$\chi_{b1}(1P)$  & $1^{++}$ & 9.8945 & 9.9038 & 9.8928 & $+1.8$ & $+11.0$ \\
$\chi_{b2}(1P)$  & $2^{++}$ & 9.9091 & 9.9188 & 9.9122 & $-3.1$ & $+6.6$ \\
$\eta_b(2S)$     & $0^{-+}$ & 9.9872 & 9.9904 & 9.9990 & $-11.8$ & $-8.6$ \\
$\Upsilon(2S)$   & $1^{--}$ & 10.0116 & 10.0145 & 10.0234 & $-11.8$ & $-8.9$ \\
$\Upsilon(3S)$   & $1^{--}$ & 10.3589 & 10.3381 & 10.3551 & $+3.8$ & $-17.0$ \\
\bottomrule
\end{tabular}
\par\smallskip\begin{minipage}{\linewidth}\footnotesize The $\eta_b(2S)$ reference is a tentative particle-listing value, not a confirmed summary-table state.\end{minipage}
\end{table*}

\subsection{Hyperfine and fine-structure splittings}\label{sec:splittings}
Table~\ref{tab:splittings} compares the hyperfine splittings ($S$-wave singlet--triplet) and $P$-wave fine-structure splittings predicted by both models with PDG 2026 values.

For charmonium, the $1S$ hyperfine splitting $M_{J/\psi}-M_{\eta_c(1S)}=107.9\,\mathrm{MeV}$ compares with $112.8\,\mathrm{MeV}$ from PDG, a $5\,\mathrm{MeV}$ underestimate, and the $2S$ splitting is $7\,\mathrm{MeV}$ low. $P$-wave fine-structure intervals are reproduced within $5\,\mathrm{MeV}$, which is unsurprising given that $k_{LS}$ and $k_T$ were tuned on precisely these splittings.

Bottomonium behaves differently under the refitted parameter set. The Cornell value $M_{\Upsilon(1S)}-M_{\eta_b}=63.2\,\mathrm{MeV}$ now exceeds the PDG mass difference of $61.7\,\mathrm{MeV}$ by $1.5\,\mathrm{MeV}$, so the $b\bar b$ hyperfine splitting is reproduced at the two-percent level. This is a direct consequence of the fitted smearing width $\sigma_g$, which controls the contact term and strongly affects the singlet--triplet separation; beyond first-order perturbation theory it can also shift the spin-weighted centroid; it should not be read as evidence that the relativistic and running-coupling corrections omitted here~\cite{ref26,ref27} are negligible, only that the fitted effective model reproduces this particular splitting.

The $P$-wave fine structure is where bottomonium is now least well reproduced. The predicted intervals $M_{\chi_{b1}}-M_{\chi_{b0}}=26.0\,\mathrm{MeV}$ and $M_{\chi_{b2}}-M_{\chi_{b1}}=14.6\,\mathrm{MeV}$ fall about 7 and $5\,\mathrm{MeV}$ short of the PDG values of 33.3 and $19.4\,\mathrm{MeV}$, a compression of roughly 20--25 percent in both intervals. With $k_{LS}=k_T=1$ imposed for bottomonium the spin--orbit and tensor strengths are not tuned, so this is an unadjusted prediction of the adopted normalisation of Eq.~\eqref{eq:spin-orbit}; the consequences of that choice are set out in Appendix~\ref{app:spinorbit}.
\begin{table*}[t]
\centering
\caption{Hyperfine and fine-structure mass splittings in MeV compared with differences of the adopted PDG masses~\cite{ref24}. All differences are evaluated before rounding.}
\label{tab:splittings}
\small
\setlength{\tabcolsep}{4pt}
\begin{tabular}{lrrr}
\toprule
Splitting & Cornell & Screened & Reference \\
\midrule
\multicolumn{4}{l}{\textit{Charmonium hyperfine}} \\
$M_{J/\psi} - M_{\eta_c}(1S)$ & 107.9 & 114.2 & 112.8 \\
$M_{\psi(2S)} - M_{\eta_c}(2S)$ & 41.4 & 40.7 & 48.3 \\
\multicolumn{4}{l}{\textit{Charmonium P-wave fine structure}} \\
$M_{\chi_{c1}} - M_{\chi_{c0}}$ & 94.8 & 98.1 & 95.2 \\
$M_{\chi_{c2}} - M_{\chi_{c1}}$ & 40.8 & 43.4 & 45.5 \\
\multicolumn{4}{l}{\textit{Bottomonium hyperfine}} \\
$M_{\Upsilon(1S)} - M_{\eta_b}$ & 63.2 & 66.7 & 61.7 \\
\multicolumn{4}{l}{\textit{Bottomonium P-wave fine structure}} \\
$M_{\chi_{b1}} - M_{\chi_{b0}}$ & 26.0 & 26.5 & 33.3 \\
$M_{\chi_{b2}} - M_{\chi_{b1}}$ & 14.6 & 15.0 & 19.4 \\
\bottomrule
\end{tabular}

\end{table*}


\section{Wavefunction properties and decay constants}\label{sec:wavefunctions}
The squared wavefunction at the origin for $S$-wave states is calculated from an auxiliary spin-averaged Cornell Hamiltonian at the frozen historical parameters. This auxiliary problem imposes the regular boundary $u(0)=0$ and determines $R(0)$ by matching to the local Frobenius series, as described in Section~\ref{sec:convergence}. It gives $|R_{1S}(0)|^2=1.3915\,\mathrm{GeV}^3$ for charmonium and $9.6347\,\mathrm{GeV}^3$ for bottomonium. The singlet and triplet share this origin amplitude within the common-wavefunction approximation. The physical masses and state-dependent radii retain the finite-cutoff singlet or triplet spectrum: $r_{\mathrm{RMS}}(J/\psi)=0.415\,\mathrm{fm}$ and $r_{\mathrm{RMS}}(\Upsilon(1S))=0.227\,\mathrm{fm}$. These differ from the auxiliary spin-averaged RMS radii, $0.402$ and $0.222\,\mathrm{fm}$, respectively. The origin correction is not a recalibration of the historical spectrum.

Table~\ref{tab:wf} gives common-wavefunction leading-order estimates and vector-current corrected decay constants. The correction in Eq.~\eqref{eq:ee} is specific to a vector current; applying that factor to pseudoscalars would not define $f_{\eta_c}$ or $f_{\eta_b}$. Corrected pseudoscalar entries and their percentage comparisons are therefore not quoted. Published pseudoscalar lattice values are provided only as contextual references~\cite{ref28,ref29}; quantitative comparison requires the appropriate axial-current matching and control of the common-wavefunction approximation.

For $J/\psi$, $f_V=408.9\,\mathrm{MeV}$ is about $1.6\%$ below the phenomenological value $415.6\,\mathrm{MeV}$ inferred from the adopted electronic width and $\alpha=1/137.036$. For $\Upsilon(1S)$, $f_V=780.6\,\mathrm{MeV}$ is $20.3\%$ above the HPQCD result $649\pm31\,\mathrm{MeV}$~\cite{ref30}. The same HPQCD study obtains an experimental-width extraction of $689\pm5\,\mathrm{MeV}$ using $\alpha_{\rm QED}(m_b)=1/132$, and predicts $\Gamma_{ee}=1.19(11)\,\mathrm{keV}$. Using $\alpha=1/137.036$ in the experimental-width extraction instead gives approximately $715\,\mathrm{MeV}$. These coupling conventions must be kept explicit when comparing inferred decay constants.

Current matching, relativistic corrections, and omitted spin dependence can affect these results. Their signs and magnitudes are not established by this calculation, and they are not included in the local parameter-sensitivity bands.

Supplementary Fig.~S1 shows representative radial wavefunctions $u(r)=rR(r)$ under both potentials. The differences between the curves extend across the radial support of each state.
\begin{table*}[t]
\centering
\caption{Wavefunction properties of selected Cornell S-wave mesons at the frozen historical parameters. The auxiliary spin-averaged origin wavefunction satisfies the regular boundary $u(0)=0$; $|R(0)|^2$ is obtained by matching to its local Frobenius series. The state-dependent $r_{\rm RMS}$ and the mass $M$ used in the decay constants retain the calibrated finite-cutoff singlet or triplet spectrum with $u(0.001\,\mathrm{GeV}^{-1})=0$. These deliberately distinct numerical conventions are discussed in the text. $f_{\rm LO}=\sqrt{3|R(0)|^2/(\pi M)}$, and for vector states $f_V=f_{\rm LO}\sqrt{1-16\alpha_s^{\rm dec}/(3\pi)}$. A dash means no matched pseudoscalar axial-current correction has been calculated. The reference column contains contextual lattice values and phenomenological vector-width inversions.}
\label{tab:wf}
\small
\setlength{\tabcolsep}{4pt}
\begin{tabular}{lrrrrr}
\toprule
Meson & $|R(0)|^2$ (GeV$^3$) & $r_{\rm RMS}$ (fm) & $f_{\rm LO}$ (MeV) & $f_V$ (MeV) & $f_{\rm ref}$ (MeV) \\
\midrule
$\eta_c(1S)$ & 1.3915 & 0.366 & 667.4 & --- & 387(3)(3) \\
$J/\psi(1S)$ & 1.3915 & 0.415 & 655.7 & 408.9 & 416 \\
$\eta_c(2S)$ & 0.7643 & 0.834 & 448.4 & --- & --- \\
$\psi(2S)$ & 0.7643 & 0.864 & 445.8 & 278.0 & 294 \\
$\eta_b(1S)$ & 9.6347 & 0.208 & 989.5 & --- & 667(6) \\
$\Upsilon(1S)$ & 9.6347 & 0.227 & 986.1 & 780.6 & 649(31) \\
\bottomrule
\end{tabular}
\par\smallskip\begin{minipage}{\linewidth}\footnotesize Lattice references: $f_{\eta_c}=387(3)(3)$ MeV~\cite{ref29}, $f_{\eta_b}=667(6)$ MeV~\cite{ref28}, and $f_\Upsilon=649(31)$ MeV~\cite{ref30}. The phenomenological values 416 and 294 MeV use the adopted widths and $\alpha(0)$. That extraction convention differs from the running-$\alpha$ convention used in the cited bottomonium lattice comparison.\end{minipage}
\end{table*}


\section{Annihilation decay widths}\label{sec:annihilation}
Leptonic and two-photon annihilation widths are computed from Eqs.~\eqref{eq:ee}--\eqref{eq:gg}; full results are given in Table~\ref{tab:leptonic}. With the regular auxiliary origin amplitudes, the corrected electronic widths of $J/\psi$ and $\psi(2S)$ are $5.36$ and $2.09\,\mathrm{keV}$, respectively, $3.0\%$ and $10.5\%$ below the adopted reference values. For $\Upsilon(1S)$, $\Upsilon(2S)$ and $\Upsilon(3S)$ the predictions are $19.1\%$, $6.9\%$ and $7.3\%$ above the corresponding references. The agreement is therefore state dependent and does not support a uniform few-percent accuracy claim for bottomonium.

The $\eta_c(1S)$ two-photon width is $19.74\,\mathrm{keV}$ at leading order and $12.10\,\mathrm{keV}$ with the retained NLO correction, $89.1\%$ above the direct PDG fit $6.4\pm0.5\,\mathrm{keV}$~\cite{ref24}. The reference uncertainty already includes the PDG scale factor. For $\eta_c(2S)$ the prediction is $4.49\,\mathrm{keV}$; its comparison in Table~\ref{tab:leptonic} retains the approximate asymmetric product reference rather than a new direct fit. At $\alpha_s^{\mathrm{dec}}=0.36$, the vector-width correction factor $1-16\alpha_s^{\mathrm{dec}}/(3\pi)=0.389$ differs strongly from unity, so higher orders cannot be assumed negligible for this fixed-coupling prescription~\cite{ref20,ref31}. Relativistic effects, current matching and the common-wavefunction approximation can all affect these annihilation observables; their separate contributions are not determined here.

The leading-order two-gluon width of $\eta_c(1S)$ is $54.04\,\mathrm{MeV}$, already above the PDG total width $30.0\pm0.5\,\mathrm{MeV}$~\cite{ref24}. The retained NLO prescription increases it by $55\%$ to $83.77\,\mathrm{MeV}$. An exact partial width cannot exceed the total width, so even the LO value fails this physical consistency test. Omitting an NLO column does not resolve the discrepancy. Correcting the numerical origin extraction therefore exposes, rather than removes, the limitations of the retained decay prescription. These results are diagnostics of that approximation and are not precision predictions; the local parameter-sensitivity bands do not include the missing theoretical corrections.

\begin{table*}[t]
\centering
\caption{Cornell leptonic and two-photon annihilation widths in keV using the regular auxiliary spin-averaged origin amplitudes and the frozen finite-cutoff physical masses specified in Table~\ref{tab:wf}. LO denotes leading order and QCD the stated first-order correction at fixed $\alpha_s^{\rm dec}=0.36$ for charmonium and 0.22 for bottomonium. Vector reference widths retain the adopted PDG 2026 evaluations~\cite{ref24}. The $\eta_c(1S)$ reference is the direct PDG two-photon fit $6.4\pm0.5$ keV, including its quoted scale factor. The $\eta_c(2S)$ row retains the approximate asymmetric product reference $2.09^{+1.19}_{-1.30}$ keV; it is not a new direct fit or a covariance-complete evaluation. Two-photon predictions use $\Gamma_{\gamma\gamma}^{\rm LO}=12\alpha^2e_Q^4|R(0)|^2/M^2$. A dash indicates no applicable or available value.}
\label{tab:leptonic}
\small
\setlength{\tabcolsep}{4pt}
\begin{tabular}{lrrrrrr}
\toprule
Meson & $\Gamma_{ee}^{\rm LO}$ & $\Gamma_{ee}^{\rm QCD}$ & $\Gamma_{ee}^{\rm ref}$ & $\Gamma_{\gamma\gamma}^{\rm LO}$ & $\Gamma_{\gamma\gamma}^{\rm QCD}$ & $\Gamma_{\gamma\gamma}^{\rm ref}$ \\
\midrule
$J/\psi(1S)$ & 13.79 & 5.36 & $5.53\pm0.10$ & --- & --- & --- \\
$\psi(2S)$ & 5.37 & 2.09 & $2.33\pm0.04$ & --- & --- & --- \\
$\eta_c(1S)$ & --- & --- & --- & 19.74 & 12.10 & $6.4\pm0.5$ \\
$\eta_c(2S)$ & --- & --- & --- & 7.32 & 4.49 & $2.09^{+1.19}_{-1.30}$ \\
$\Upsilon(1S)$ & 2.55 & 1.60 & $1.340\pm0.018$ & --- & --- & --- \\
$\Upsilon(2S)$ & 1.04 & 0.65 & $0.612\pm0.011$ & --- & --- & --- \\
$\Upsilon(3S)$ & 0.76 & 0.48 & $0.443\pm0.008$ & --- & --- & --- \\
$\eta_b(1S)$ & --- & --- & --- & 0.86 & 0.66 & --- \\
\bottomrule
\end{tabular}
\end{table*}


\section{E1 and M1 radiative transitions}\label{sec:radiative}
Table~\ref{tab:e1} gives the E1 widths for the main charmonium $1P\to1S$ decays, using the Wigner $6j$ coefficient and the recoil factor $E_f/M_i$. These full radial overlaps retain the historical spin-dependent wavefunctions and do not use the auxiliary origin amplitude. For $\chi_{c0}\to J/\psi\,\gamma$, the prediction is $164.7\,\mathrm{keV}$ compared with $167.4\pm11.7\,\mathrm{keV}$. The $\chi_{c1}$ and $\chi_{c2}$ predictions are $333.5$ and $429.1\,\mathrm{keV}$, approximately $20.0\%$ and $16.4\%$ above the reference products $278.0\pm11.6$ and $368.6\pm16.5\,\mathrm{keV}$~\cite{ref24}.

For these three reference products $\Gamma_\gamma=B\Gamma_{\rm tot}$, the first-order propagated variance includes the published PDG fit correlations,
\begin{equation}\label{eq:width-variance}
 \sigma_{\Gamma_\gamma}^2=B^2\sigma_{\Gamma_{\rm tot}}^2+\Gamma_{\rm tot}^2\sigma_B^2+2B\Gamma_{\rm tot}\rho\,\sigma_B\sigma_{\Gamma_{\rm tot}}.
\end{equation}
In Eq.~\eqref{eq:width-variance}, the correlation coefficients are $-0.02$, $-0.55$ and $-0.49$ for $\chi_{c0}$, $\chi_{c1}$ and $\chi_{c2}$, respectively~\cite{ref24}. For $h_c\to\eta_c\gamma$, the prediction is $474.0\,\mathrm{keV}$; the PDG total width $0.78\pm0.28\,\mathrm{MeV}$ and branching fraction $(64\pm5)\%$ give $499.2\pm183.4\,\mathrm{keV}$. For this channel the covariance is unavailable and the displayed uncertainty uses independent-product propagation as an explicit approximation. The large reference uncertainty constrains the model only loosely. Its radial overlap is an ordinary nodeless $1P$--$1S$ overlap.

The M1 widths test spin-flip overlap integrals. Relativistic corrections are generally suppressed by powers of the quark velocity for allowed transitions, but can become relatively important when the leading overlap is suppressed in hindered transitions~\cite{ref22}. We obtain $2.223\,\mathrm{keV}$ for $J/\psi\to\eta_c\gamma$. The PDG total width $92.6\pm1.7\,\mathrm{keV}$ and branching fraction $(1.82\pm0.15)\%$ give $1.685\pm0.142\,\mathrm{keV}$ with the same independent-product approximation, so the model is about 32\% high. The predicted $\Upsilon(1S)\to\eta_b\gamma$ width is $0.01176\,\mathrm{keV}$. These results do not quantify the omitted relativistic or coupled-channel corrections.

\begin{table*}
\centering
\caption{Cornell E1 partial widths in keV for charmonium $1P\to1S$ transitions. Model predictions retain the frozen production photon energies and radial integrals with the corrected recoil factor $E_f/M_i$. The $\chi_{cJ}$ reference errors use first-order product propagation with the published PDG fit correlations $\rho=-0.02,-0.55,-0.49$ for $J=0,1,2$ respectively~\cite{ref24}. These errors are approximate because the published marginal uncertainties and correlations are rounded and some marginal errors include PDG scale factors; they do not reconstruct the complete unrounded fit likelihood. For $h_c$, independent-product propagation is retained as an approximation because its input covariance has not been established here.}
\label{tab:e1}
\begin{tabular}{llrrr}
\toprule
Initial & Final & $\Gamma_{\rm E1}$ (keV) & Reference (keV) & Diff. (\%) \\
\midrule
$\chi_{c0}(1P)$ & $J/\psi\,\gamma$ & 164.7 & $167.4\pm11.7$ & $-1.6$ \\
$\chi_{c1}(1P)$ & $J/\psi\,\gamma$ & 333.5 & $278.0\pm11.6$ & $+20.0$ \\
$\chi_{c2}(1P)$ & $J/\psi\,\gamma$ & 429.1 & $368.6\pm16.5$ & $+16.4$ \\
$h_c(1P)$ & $\eta_c\,\gamma$ & 474.0 & $499.2\pm183.4$ & $-5.1$ \\
\bottomrule
\end{tabular}
\end{table*}


\section{Baseline screened potential analysis}\label{sec:screened-analysis}
All scans and central-spectrum comparisons in this section refer to the frozen baseline parameters and calibration history described in Section~\ref{sec:numerical}. The independently recalibrated results in Section~\ref{sec:matched-calibration} are separate tests of those historical choices.

\subsection{Grid scan and selection of optimal \texorpdfstring{$\mu$}{mu}}\label{sec:mu-scan}
\begin{figure*}[t]
\centering
\includegraphics[width=\textwidth]{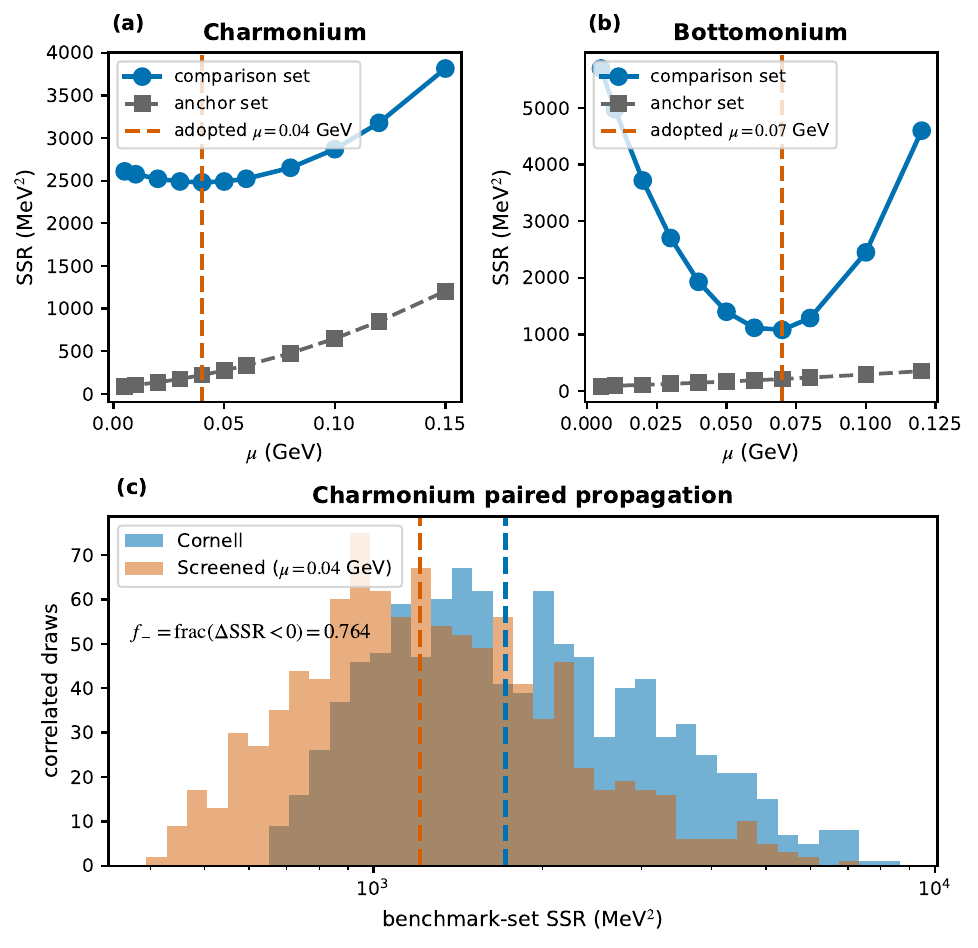}
\caption{(a,b) Frozen production residual sums over the comparison and anchor sets versus screening mass. Dashed vertical lines mark the adopted grid points. The comparison sets differ from the nine-state benchmark sets and retain the scan's original mass inputs. Bottom panel: charmonium benchmark SSR distributions reconstructed from all 1000 paired mass draws using the updated $\psi(4040)$ reference of 4.040 GeV. Dashed vertical lines are medians. The empirical fraction with $\Delta\mathrm{SSR}<0$ is $f_-=0.764$; it is not a posterior probability or a $p$-value}
\label{fig:screening_scan}
\end{figure*}

Table~\ref{tab:gridscan} and Fig.~\ref{fig:screening_scan} display the comparison SSR from the $\mu$-selection scan as a function of the screening mass. The scan has a minimum at $\mu=0.04\,\mathrm{GeV}$. Evaluated over the nine benchmark states of Table~\ref{tab:cc_masses} with the final spin-correction treatment, the screened fit at $\mu=0.04\,\mathrm{GeV}$ gives a lower central-value SSR on this selected benchmark set, $610\,\mathrm{MeV}^2$ against $1338\,\mathrm{MeV}^2$ for the Cornell model, an approximately 54\% reduction. For small $\mu r$, the confinement approaches a linear form; separately refitted couplings and tensions can still differ from the Cornell baseline. At larger values the screening suppresses the confinement too aggressively and the SSR rises steeply. The charmonium grid spans $\mu=0.005$--$0.15\,\mathrm{GeV}$ at eleven grid points; the bottomonium grid likewise runs from $0.005$ to $0.12\,\mathrm{GeV}$ at eleven grid points.

One feature of this comparison should be stated explicitly, since it limits how the approximately 54\% may be interpreted. The Cornell parameters are held at the values of Table~\ref{tab:params} throughout, while the screened model is allowed to refit $\{\alpha_s,b_{\mathrm{scr}}\}$ at every $\mu$. The comparison is therefore made at a fixed Cornell parameter point and not between two independently re-optimised fits, and a residual gain of this size is within the range that the extra fitting freedom on the screened side can account for on its own. This is a further reason for caution in interpreting the approximately 54\% as a physical effect, and it is consistent with the correlated-propagation result of Section~\ref{sec:uq}.

A second feature concerns the state set rather than the parameters, and it should be recorded with the same candour. The approximately 54\% reduction is a benchmark-set figure. On the comparison set, the set the screening mass is actually selected on, the ordering reverses: the Cornell SSR is $1847\,\mathrm{MeV}^2$ against $2482\,\mathrm{MeV}^2$ for the screened fit at $\mu=0.04\,\mathrm{GeV}$, so screening is 34\% worse there. The two statements are not in conflict, and a single state in each direction accounts for the difference. The benchmark set contains $\psi(3S)$, which screening moves from $+32.0$ to $+10.3\,\mathrm{MeV}$ and which alone supplies 1027 of the $1338\,\mathrm{MeV}^2$ Cornell benchmark SSR. The comparison set contains $\psi(1{}^3D_1)$ instead, which screening moves the wrong way, from $+39.2$ to $+44.5\,\mathrm{MeV}$, and which contributes 1537 and $1978\,\mathrm{MeV}^2$ to the Cornell and screened comparison SSR, respectively. Neither state enters the anchor set or the Hessian fit set, and both comparisons involve model assignments and possible configuration mixing (Section~\ref{sec:state-sets}). Both figures are retained because their sign change is the relevant result: selecting one as a universal measure of screening would conceal the state-membership dependence. This is the charmonium counterpart of the bottomonium statement below, where the comparison set favours screening and the benchmark set does not.

An independent scan with spacing $0.0025\,\mathrm{GeV}$ was rerun using the same unweighted four-anchor objective and frozen target masses as the production fit. It gives a charmonium minimum at $\mu=0.0400\,\mathrm{GeV}$ with comparison SSR $2480.40\,\mathrm{MeV}^2$, and a bottomonium minimum at $0.0675\,\mathrm{GeV}$ with $1065.73\,\mathrm{MeV}^2$. The small difference from the production charmonium table reflects optimization precision. The production scan retains its rounded target masses; full-precision PDG reporting targets are used for the central benchmark and paired reporting comparisons. The earlier fine-scan code used a different, weighted objective; its results could not establish a solver discrepancy. The adopted production points $0.04$ and $0.07\,\mathrm{GeV}$ are retained, and all baseline screened predictions remain conditional on those choices.

For bottomonium the comparison-set SSR is lowest at $\mu=0.07\,\mathrm{GeV}$ ($1079\,\mathrm{MeV}^2$, against $4434\,\mathrm{MeV}^2$ for Cornell on the same set) among the scanned production points; the bottomonium minimum is the sharper of the two, lying $37\,\mathrm{MeV}^2$ below its nearest neighbour. This does not establish a general improvement, because the comparison set includes $\Upsilon(4S)$, which the Cornell fit misses badly: on the nine-state benchmark set the screened RMS is $10.70\,\mathrm{MeV}$, versus $6.59\,\mathrm{MeV}$ for Cornell. Cornell has the smaller residual score on this frozen nine-state $b\bar b$ benchmark; this is distinct from the new matched calibration, and the two state sets must not be conflated.
\begin{table*}[t]
\centering
\caption{Production charmonium comparison-set screening scan: screening mass $\mu$, refitted $\alpha_s$ and $b_{\rm scr}$, and comparison SSR. The original scan used its frozen PDG mass inputs, not the updated benchmark reporting values. The adopted grid point is bold. The shallow grid minimum is a selection, not a measurement of $\mu$. An independent finite-difference scan using the same unweighted anchor objective confirms an interior minimum at $\mu=0.0400$ GeV; the bottomonium fine-grid minimum is $0.0675$ GeV.}
\label{tab:gridscan}
\small
\setlength{\tabcolsep}{4pt}
\begin{tabular}{rrrr}
\toprule
$\mu$ (GeV) & $\alpha_s$ & $b_{\rm scr}$ (GeV$^2$) & $\mathrm{SSR}_{\rm comp}$ (MeV$^2$) \\
\midrule
0.005 & 0.5492 & 0.1468 & 2609.4 \\
0.01 & 0.5507 & 0.1486 & 2575.4 \\
0.02 & 0.5537 & 0.1523 & 2522.7 \\
0.03 & 0.5567 & 0.1560 & 2491.1 \\
\textbf{0.04} & \textbf{0.5597} & \textbf{0.1598} & \textbf{2480.3} \\
0.05 & 0.5626 & 0.1636 & 2490.6 \\
0.06 & 0.5656 & 0.1675 & 2522.8 \\
0.08 & 0.5716 & 0.1756 & 2652.0 \\
0.1 & 0.5777 & 0.1839 & 2869.9 \\
0.12 & 0.5837 & 0.1925 & 3178.9 \\
0.15 & 0.5927 & 0.2058 & 3815.6 \\
\bottomrule
\end{tabular}

\end{table*}

\subsection{Cornell versus screened mass comparison}\label{sec:screened-masses}
Screened model predictions at the optimal $\mu$ are listed in Tables~\ref{tab:cc_masses} and~\ref{tab:bb_masses}. Supplementary Fig.~S3 compares the absolute deviations for both systems. Supplementary Tables~S1 and~S2 give the full charmonium and bottomonium spectra, respectively. The charmonium improvement sits in the excited $S$-wave sector. $\eta_c(2S)$ moves from $-6.9$ to $-1.3\,\mathrm{MeV}$, $\psi(2S)$ from $-13.8$ to $-8.9\,\mathrm{MeV}$, and $\psi(3S)$ from $+32.0$ to $+10.3\,\mathrm{MeV}$. The ground-state $J/\psi$ also improves noticeably, from $-6.1$ to $-0.2\,\mathrm{MeV}$. Against this, the $1P$ levels move upward by $9$--$15\,\mathrm{MeV}$, which leaves them approximately $9$--$12\,\mathrm{MeV}$ above experiment where the Cornell model had them within $6\,\mathrm{MeV}$. The trade-off is physically reasonable: excited states probe larger $r$ where the screened and Cornell potentials differ most, while the $1P$ states sit at an intermediate range where the two forms remain close.

For bottomonium at the production point $\mu=0.07\,\mathrm{GeV}$, the comparison-set SSR is lower than at neighbouring grid points, but the nine-state benchmark SSR increases from 391 to $1030\,\mathrm{MeV}^2$. The gain and the loss sit in different places: screening improves the $2S$ levels (from $-11.8$ to $-8.6$ and $-8.9\,\mathrm{MeV}$) and $\Upsilon(4S)$, while pushing the whole $1P$ multiplet up by $9$--$10\,\mathrm{MeV}$ and $\Upsilon(3S)$ down from $+3.8$ to $-17.0\,\mathrm{MeV}$. Cornell consequently has the smaller score on this frozen nine-state $b\bar b$ benchmark, rather than a general advantage under recalibration.

The difference between charmonium and bottomonium traces back to the spatial extent of their wavefunctions relative to the screening scale. The screened confinement term $(b/\mu)(1-e^{-\mu r})$ can be expanded for small $\mu r$ as
\begin{equation}\label{eq:screening-expansion}
 V_{\mathrm{conf,scr}}(r)=br-\tfrac12b\mu r^2+\mathcal O(b\mu^2r^3),
\end{equation}
so that the deviation from the linear term grows as $\tfrac12b\mu\langle r^2\rangle$. Taken alone this term is large. With $b_{\mathrm{scr}}\mu=0.16\times0.04=6.4\times10^{-3}\,\mathrm{GeV}^3$ and $\langle r^2\rangle=0.75\,\mathrm{fm}^2$ for $\psi(2S)$, obtained from $r_{\mathrm{RMS}}=0.86\,\mathrm{fm}$ as computed from that state's own wavefunction (Table~\ref{tab:wf}), it gives $-61\,\mathrm{MeV}$. This exceeds the net shift of this level because it omits the simultaneous changes in the linear and Coulomb terms.

The resolution is that Eq.~\eqref{eq:screening-expansion} is not the Cornell-to-screened difference. The screened fit also moves the string tension, $b=0.1425\to0.1598\,\mathrm{GeV}^2$, and the coupling, $\alpha_s=0.5461\to0.5597$. The refitted linear term therefore raises the potential by $(b_{\mathrm{scr}}-b)r$ while the quadratic screening term lowers it, and over the range of $r$ that the low-lying states occupy the two nearly cancel. What survives is a residue of a few MeV to a few tens of MeV, with a sign set by which of the two terms dominates for a given state.

The quantity that actually predicts the shifts is the full first-order matrix element
\begin{equation}\label{eq:potential-shift}
 \langle\delta H\rangle=\langle\psi_{\mathrm{Cornell}}|H_{\mathrm{scr}}-H_{\mathrm{Cornell}}|\psi_{\mathrm{Cornell}}\rangle,
\end{equation}
evaluated with both refitted parameters and every changed interaction: the central potential, the S-wave hyperfine term, and the perturbative spin--orbit and tensor terms with their specified integration cutoffs. At fixed $m_Q$ the kinetic term cancels. The independent calculation gives a maximum discrepancy of $2.32\,\mathrm{MeV}$ from the exact screened-minus-Cornell benchmark masses. Keeping only the central-potential difference gives a $4.50\,\mathrm{MeV}$ discrepancy for $\chi_{c0}(1P)$, so a central-only interpretation would not support a 3 MeV bound. Equation~\eqref{eq:potential-shift} describes the first-order full-interaction comparison.

Bottomonium is compact by comparison: $r_{\rm RMS}(\Upsilon(1S))\simeq0.23\,\mathrm{fm}$, compared with about $0.86\,\mathrm{fm}$ for $\psi(2S)$. Screening depends on both the state's radial distribution and the length $\mu^{-1}$; the relevant expansion parameter is $\mu r$, with radii expressed in GeV$^{-1}$. Refitting the tension and coupling can partly cancel the direct screening shift. Spatial compactness helps interpret the pattern but does not by itself determine the selected values $0.04$ and $0.07\,\mathrm{GeV}$ or prove a preference between the two confinement forms.

\subsection{Literature comparison}\label{sec:literature-comparison}
Table~\ref{tab:rms} collects the root-mean-square deviations of both models over the nine benchmark states of each system. The charmonium figures are of the same order as those reported for recent Cornell and screened treatments of these states~\cite{ref7,ref10,ref32}. For bottomonium, Bokade and Bhaghyesh~\cite{ref14} have computed spectra with a relativistic screened potential and Kaushal and Bhaghyesh~\cite{ref15} with a nonrelativistic one, both overlapping with the $b\bar b$ half of this work; differences in the dynamical assumptions and calibration sets prevent a direct attribution of residual differences to screening alone.

We deliberately do not tabulate a long state-by-state comparison of central values against those calculations, because the uncertainty constructions are not uniform across the literature. Mateu et al.~\cite{ref12}, for example, give a correlated Cornell calibration and propagate its parameter uncertainty to masses, whereas several spectrum surveys cited above emphasize central predictions. The distinct purpose is to test a Cornell--screened ranking against state membership, prescribed dependence between model fluctuations, and matched recalibration, with each numerical construction kept explicit. It is not claimed to be the first uncertainty analysis of a Cornell potential.
\begin{table}[t]
\centering
\caption{Root-mean-square mass deviations from the adopted PDG reference masses~\cite{ref24}, evaluated over the nine benchmark states in Tables~\ref{tab:cc_masses} and~\ref{tab:bb_masses}.}
\label{tab:rms}
\small
\setlength{\tabcolsep}{4pt}
\begin{tabular}{lrr}
\toprule
Model & $\delta_{\rm RMS}(c\bar c)$ (MeV) & $\delta_{\rm RMS}(b\bar b)$ (MeV) \\
\midrule
Cornell  & 12.2 & 6.6 \\
Screened & 8.2 & 10.7 \\
\bottomrule
\end{tabular}

\end{table}


\section{Correlated uncertainty propagation}\label{sec:uq}
\subsection{Construction and interpretation}
Let $\boldsymbol\theta_0=(m_Q,\alpha_s,b,\sigma_g)$ denote the adopted Cornell parameter point. The local sensitivity objective is
\begin{equation}
 \chi^2(\boldsymbol\theta)=\sum_i\left[\frac{M_i(\boldsymbol\theta)-M_i^{\rm ref}}{s_i}\right]^2 .\label{eq:objective}
\end{equation}
The charmonium Hessian set contains eight states: seven have baseline $s_i=10$ MeV and $\psi(2S)$ has 15 MeV. The bottomonium Hessian set has $s_i=10$ MeV for $\eta_b(1S)$ and $\Upsilon(1S)$, 15 MeV for the $\chi_{bJ}(1P)$ triplet and $\Upsilon(2S)$, and 20 MeV for $\Upsilon(3S)$. A reference scale $r_{\rm ref}=5$, 10, or 20 MeV multiplies every baseline assignment by $r_{\rm ref}/(10\,{\rm MeV})$. Consequently the bottomonium denominators at the 20 MeV reference scale are 20, 20, 30, 30, 30, 30, and 40 MeV, not a uniform 20 MeV.

The frozen charmonium Hessian input uses 3.6377 GeV for $\eta_c(2S)$, while the nine-state reporting target is 3.6378 GeV. Fit-set $\Delta\mathrm{SSR}$ values are reconstructed from the paired mass columns with the frozen 3.6377 GeV fit target; benchmark values use 3.6378 GeV. The reporting reference for the candidate $\psi(3S)$ assignment is updated to the PDG 2026 $\psi(4040)$ mass of 4.040 GeV; full-precision PDG central values are used consistently for all reporting benchmarks, while the frozen calibration and Hessian targets are retained. Replacing only the $\eta_c(2S)$ fit target by the updated rounded value changes any of the 3000 charmonium fit-set differences by at most $2.22\,\mathrm{MeV}^2$ and changes three draw signs, all in the 5 MeV sensitivity scenario. At the production scale, the rounded median moves from $+235$ to $+234\,\mathrm{MeV}^2$ and the central 68\% interval from $[-283,+743]$ to $[-285,+742]\,\mathrm{MeV}^2$. The negative fraction remains 0.324, and the qualitative conclusion is unchanged.

The numerical Hessian $H_{jk}=\partial_j\partial_k\chi^2$ is evaluated with relative steps $h_j=0.03|\theta_{0j}|$. Because the adopted point is not in general stationary, its local expansion is
\begin{equation}\label{eq:objective-expansion}
 \chi^2(\boldsymbol\theta_0+\delta\boldsymbol\theta)
 =\chi_0^2+\boldsymbol g^{\mathsf T}\delta\boldsymbol\theta
 +\tfrac12\delta\boldsymbol\theta^{\mathsf T}H\delta\boldsymbol\theta
 +O(\|\delta\boldsymbol\theta\|^3),
\end{equation}
where $\boldsymbol g=\nabla\chi^2(\boldsymbol\theta_0)$. We define the curvature-based Gaussian sensitivity covariance by
\begin{equation}
 C=2H^{-1}.\label{eq:covariance}
\end{equation}
The Gaussian is deliberately centred at the adopted point. It is not inferred by treating the expansion in Eq.~\eqref{eq:objective-expansion} as a likelihood: a nonzero gradient would shift the centre of such a quadratic likelihood. The parameters were not all obtained by minimizing Eq.~\eqref{eq:objective}, so $C$ is not the formal covariance of a single statistical fit.

The historical Cornell mass ensembles contain $N=1000$ parameter vectors per system and reference scale, generated from $\mathcal N(\boldsymbol\theta_0,C)$ subject to the positive-domain condition described below. Their spectra and paired mass scores are retained. The marginal screened ensembles use their own two-parameter Hessians in $(\alpha_s,b_{\rm scr})$ while $m_Q$, $\sigma_g$, and the selected $\mu$ are fixed. Their spreads are therefore conditional. For the direct model comparison, Cornell and screened calculations are paired: $m_Q$ and $\sigma_g$ are shared, and the same fractional displacement in $\alpha_s$ and $b$ is transferred to the screened central point. Each difference is evaluated using this chosen common-parameter fluctuation. This pairing is a sensitivity convention, not a joint covariance estimated from a simultaneous fit; the paired screened distribution differs from its two-parameter marginal ensemble.

The S-wave origin-observable propagation is evaluated separately with the regular spin-averaged auxiliary solution at the same frozen parameter centers and covariances. Five system--scale cases use new positive-domain Gaussian samples of 1000 draws each; the bottomonium 20 MeV case reuses the 1000 saved historical Cornell parameter draws and available masses. The new samples do not reproduce historical paired-mass sample identifiers or their joint output clouds. Each draw supplies the regular auxiliary origin amplitude and radius, while decay constants and algebraic annihilation widths use the appropriate singlet or triplet mass from the retained finite-cutoff spectral convention. This origin-only update does not change the historical mass scores. E1 and M1 transition widths are reported only at the central parameter points; their inter-channel overlap integrals are not recomputed for the 1000 draws and no propagated radiative uncertainty is claimed.

Physical parameters must remain positive. The largest documented truncation occurs in the broad historical bottomonium reference-scale-20 Cornell distribution. There, proposals with any nonpositive parameter are rejected and sampling continues until 1000 valid draws are obtained. The historical run reports 44 rejected proposals. The unconditioned marginal $\sigma_g$ width is 1.8224 GeV around 3.0209 GeV; the corresponding normal distribution places 0.0487 of its probability below zero. This is conditioning on the positive parameter domain. It changes the accepted distribution from an untruncated multivariate normal. Among the five new origin-only samples, one proposal is rejected for bottomonium at 10 MeV and none in the other four cases. Reusing the accepted historical bottomonium 20 MeV sample retains its original conditioning.

The quoted interval endpoints use the inverse empirical distribution: $Q(p)=x_{(\lceil Np\rceil)}$ for sorted draws. Medians use the conventional average of the two middle values for even $N$. They are not confidence or credible intervals because neither frequentist coverage nor a Bayesian posterior has been constructed. Similarly, the fraction of draws with one model below the other is descriptive.

\subsection{Numerical and covariance diagnostics}
Every exported Hessian, covariance, and correlation matrix is symmetric and positive definite, and each covariance independently satisfies Eq.~\eqref{eq:covariance} to floating-point precision. Reconstructing the correlation matrices from the covariances gives the stored values. Table~\ref{tab:paramunc} lists the marginal parameter widths at the production scale. At that scale the Cornell Hessian condition numbers in the stated parameter coordinates are $1.20\times10^4$ for charmonium and $2.77\times10^5$ for bottomonium. These coordinate-dependent diagnostics indicate numerical anisotropy; the large marginal $\sigma_g$ spread separately identifies substantial sensitivity to the bottomonium smearing direction. Positive definiteness alone does not establish statistical identifiability.

Repeating the Hessian with steps $1.5h_j$ changes the four Cornell widths by at most 3.0\% for charmonium and 3.2\% for bottomonium, and changes either screened block by less than 0.1\%. These step-variation statements require the corresponding production-solver runs; the independently recomputed matrix checks do not themselves validate them.

All six paired files contain 1000 finite rows. Their Cornell masses agree row by row with the corresponding Cornell ensembles. The final bottomonium file at the 20 MeV reference scale has unique sequential sample identifiers and exact exported parameter sharing. The stored samples show no radial or hyperfine ordering failure, nonfinite output, abnormal mass, or duplicate row. At the charmonium reference scale 20, the model's $1P$ fine-structure tail gives $M(\chi_{c1})>M(\chi_{c2})$ in seven Cornell marginal draws and in four screened members of the paired ensemble. The radial levels, hyperfine ordering, and fixed $J$ labels remain valid, so these are retained as model-tail outcomes rather than misidentified eigenstates.

\subsection{Sampling and convergence diagnostics}
\begin{figure*}[t]
\centering\includegraphics[width=\textwidth]{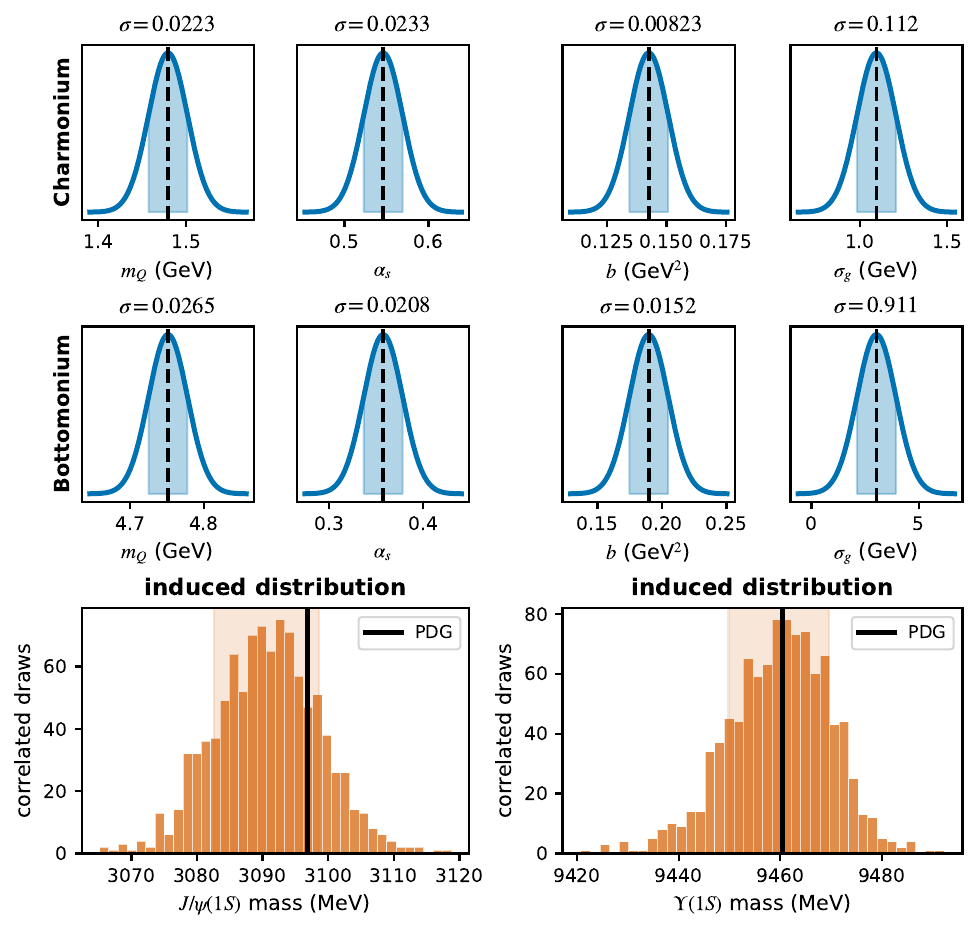}
\caption{Marginal Gaussian densities implied by the production full-Hessian covariances for the four Cornell parameters (charmonium in the first row and bottomonium in the second), and induced $J/\psi(1S)$ and $\Upsilon(1S)$ mass distributions (bottom row). Parameter shading marks one marginal standard deviation; mass-panel shading marks the empirical 16th--84th percentile interval. The black line in each mass panel marks the reference mass. Parameter correlations are retained in the generated ensemble and are not represented by the one-dimensional marginal panels}
\label{fig:densities}
\end{figure*}

\begin{figure*}[t]
\centering\includegraphics[width=.98\textwidth]{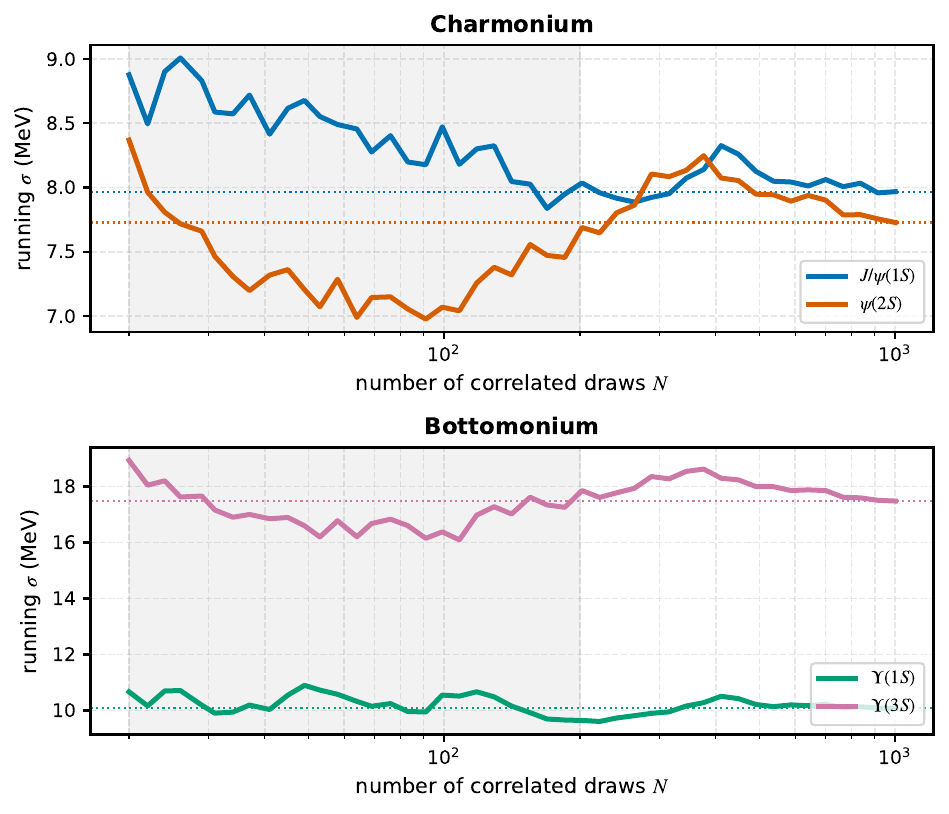}
\caption{Running sample standard deviation versus the number of correlated draws for two charmonium states (top) and two bottomonium states (bottom). Dotted horizontal lines mark the final $N=1000$ estimates; the shaded region identifies $N\leq200$. Residual Monte Carlo error remains at $N=1000$}
\label{fig:convergence}
\end{figure*}

Figure~\ref{fig:densities} shows the marginal input densities and two induced mass distributions. Supplementary Fig.~S2 shows the mass residual distributions for $J/\psi$, $\psi(2S)$, $\Upsilon(1S)$ and $\Upsilon(2S)$. Marginal panels do not imply independent sampling; the full covariance is used in the draws. Figure~\ref{fig:convergence} shows the running mass standard deviations. These provide a finite-sample stability diagnostic rather than proof of convergence to one-decimal-MeV accuracy. For an empirical fraction near one half, the binomial Monte Carlo standard error at this sample size is approximately 0.016, so differences of a few last digits should not be overinterpreted.


\begin{table*}
\centering
\caption{Marginal one-standard-deviation parameter widths at the production
10~MeV reference scale, obtained from the full numerical-Hessian covariance
$\bm C=2\bm H^{-1}$.  The screened construction varies only $\alpha_s$ and
$b_{\rm scr}$; $m_Q$, $\sigma_g$, and the selected $\mu$ are conditional
inputs.  These widths describe a local sensitivity distribution about the
adopted parameter points, not a formal fit covariance or posterior.}
\label{tab:paramunc}
\setlength{\tabcolsep}{8pt}
\begin{tabular}{lcccc}
\toprule
Parameter & CC Cornell & BB Cornell & CC Screened & BB Screened \\
\midrule
$\delta m_Q$ (GeV) & 0.0223 & 0.0265 & --- & --- \\
$\delta\alpha_s$ & 0.0233 & 0.0208 & 0.0076 & 0.0045 \\
$\delta b$ (GeV$^2$) & 0.0082 & 0.0152 & 0.0022 & 0.0044 \\
$\delta\sigma_g$ (GeV) & 0.1122 & 0.9112 & --- & --- \\
\bottomrule
\end{tabular}
\end{table*}


\subsection{Paired Cornell--screened comparison}
For either the nine-state benchmark or the Hessian fit set, define
\begin{equation}
 \Delta\mathrm{SSR}=\mathrm{SSR}_{\rm screened}-\mathrm{SSR}_{\rm Cornell}.\label{eq:dssr}
\end{equation}
In Eq.~\eqref{eq:dssr}, negative values favour the screened spectrum. Table~\ref{tab:dssr} reports both sets because they answer different questions. At the production scale all four central 68\% intervals cross zero. The charmonium median changes sign: the benchmark set favours screening, driven largely by $\psi(3S)$, whereas the fit set favours Cornell at the median. The calculation therefore does not support a state-set-independent screening preference. Bottomonium favours Cornell at the median on either set, but the production intervals again include zero.

\subsection{Reference-scale sensitivity}
Table~\ref{tab:floor} uses the historical paired mass ensembles, recomputed at each reference scale with the same random seed reused across scales. They are not statistically independent runs. No row is obtained simply by rescaling a previously generated output cloud; nonlinear spectra are reevaluated after changing the input covariance. These paired mass samples are distinct from the new origin-only samples described above. At the tight 5 MeV scale the benchmark intervals exclude zero in opposite directions for charmonium and bottomonium, while the charmonium fit-set interval still crosses zero. At 10 and 20 MeV every interval crosses zero. This behaviour reinforces the dependence on the scored state set and the adopted sensitivity scale.

\begin{table*}
\centering
\caption{Paired $\Delta\mathrm{SSR}=\mathrm{SSR}_{\rm screened}-
\mathrm{SSR}_{\rm Cornell}$ summaries at the production 10~MeV reference
scale ($N=1000$, MeV$^2$).  Negative values favour the screened model.
$f_-$ is the empirical fraction of accepted propagated draws with
$\Delta\mathrm{SSR}<0$; it is neither a $p$-value nor a posterior probability.}
\label{tab:dssr}
\setlength{\tabcolsep}{6pt}
\begin{tabular}{llrrrr}
\toprule
System & State set & Median & Central 68\% interval & Central 95\% interval & $f_-$ \\
\midrule
Charmonium & Benchmark & $-621$ & $[-1536,\,+176]$ & $[-2462,\,+987]$ & 0.764 \\
Charmonium & Fit & $+235$ & $[-283,\,+743]$ & $[-970,\,+1240]$ & 0.324 \\
Bottomonium & Benchmark & $+779$ & $[-321,\,+1589]$ & $[-1453,\,+2409]$ & 0.241 \\
Bottomonium & Fit & $+703$ & $[-205,\,+1470]$ & $[-1074,\,+2219]$ & 0.220 \\
\bottomrule
\end{tabular}
\end{table*}

\begin{table*}
\centering
\caption{Sensitivity to the uncertainty reference scale, calculated from the
actual 5, 10, and 20~MeV correlated ensembles.  ``C/S band'' is the range of
Cornell/screened one-standard-deviation mass spreads over the nine benchmark
states (MeV); $\Delta\mathrm{SSR}$ is in MeV$^2$.  The reference scale
multiplies the state-specific baseline assignments and is not a uniform
per-state error.}
\label{tab:floor}
\small
\setlength{\tabcolsep}{3.5pt}
\begin{tabular}{lrllrrr}
\toprule
System & Scale (MeV) & Set & C/S band (MeV) & Median & Central 68\% interval & $f_-$ \\
\midrule
Charmonium & 5 & Benchmark & 2.1--9.7 / 2.0--4.6 & $-692$ & $[-1144,\,-286]$ & 0.953 \\
 & 5 & Fit &  & $+204$ & $[-53,\,+464]$ & 0.210 \\
Charmonium & 10 & Benchmark & 4.1--19.5 / 4.1--9.1 & $-621$ & $[-1536,\,+176]$ & 0.764 \\
 & 10 & Fit &  & $+235$ & $[-283,\,+743]$ & 0.324 \\
Charmonium & 20 & Benchmark & 8.3--39.1 / 8.1--18.3 & $-411$ & $[-2270,\,+1129]$ & 0.589 \\
 & 20 & Fit &  & $+343$ & $[-654,\,+1401]$ & 0.362 \\
\midrule
Bottomonium & 5 & Benchmark & 3.6--8.7 / 2.7--5.9 & $+690$ & $[+159,\,+1102]$ & 0.106 \\
 & 5 & Fit &  & $+649$ & $[+197,\,+1026]$ & 0.078 \\
Bottomonium & 10 & Benchmark & 7.3--17.5 / 5.3--11.8 & $+779$ & $[-321,\,+1589]$ & 0.241 \\
 & 10 & Fit &  & $+703$ & $[-205,\,+1470]$ & 0.220 \\
Bottomonium & 20 & Benchmark & 14.7--34.9 / 10.6--23.7 & $+974$ & $[-1269,\,+2411]$ & 0.333 \\
 & 20 & Fit &  & $+802$ & $[-1075,\,+2265]$ & 0.325 \\
\bottomrule
\end{tabular}
\end{table*}


\subsection{Mass and wavefunction propagation}
For the nine benchmark states in Table~\ref{tab:massunc}, the production-scale Cornell mass standard deviations span 4.1--19.5 MeV for charmonium and 7.3--17.5 MeV for bottomonium. The conditional screened ranges are 4.1--9.1 and 5.3--11.8 MeV. These are local parameter-sensitivity spreads, so whether a reference mass lies within one standard deviation is not a goodness-of-fit test. Several screened $1P$ discrepancies and excited S-wave discrepancies exceed one propagated standard deviation.

\begin{table*}
\centering
\caption{Mass predictions from the production full-covariance propagation
($N=1000$).  Entries are the sample mean and sample standard deviation in
GeV; they are conditional within the stated local sensitivity construction
and are not frequentist confidence intervals.  All nine benchmark states are
shown, including states not used to construct the Hessian.}
\label{tab:massunc}
\setlength{\tabcolsep}{4pt}
\begin{tabular}{lC{1.7cm}C{1.9cm}C{1.7cm}C{1.9cm}C{1.7cm}}
\toprule
State & Cornell Mean & Cornell $\pm 1\sigma$ & Screened Mean
& Screened $\pm 1\sigma$ & PDG \\
\midrule
$\eta_c(1S)$     & 2.9831 & $\pm0.0098$ & 2.9820 & $\pm0.0074$ & 2.9841 \\
$J/\psi(1S)$     & 3.0907 & $\pm0.0080$ & 3.0964 & $\pm0.0045$ & 3.0969 \\
$h_c(1P)$        & 3.5225 & $\pm0.0055$ & 3.5356 & $\pm0.0043$ & 3.5254 \\
$\chi_{c0}(1P)$  & 3.4158 & $\pm0.0066$ & 3.4240 & $\pm0.0042$ & 3.4155 \\
$\chi_{c1}(1P)$  & 3.5104 & $\pm0.0041$ & 3.5223 & $\pm0.0041$ & 3.5107 \\
$\chi_{c2}(1P)$  & 3.5510 & $\pm0.0085$ & 3.5658 & $\pm0.0050$ & 3.5562 \\
$\eta_c(2S)$     & 3.6307 & $\pm0.0074$ & 3.6363 & $\pm0.0050$ & 3.6378 \\
$\psi(2S)$       & 3.6720 & $\pm0.0077$ & 3.6770 & $\pm0.0055$ & 3.6861 \\
$\psi(3S)$       & 4.0714 & $\pm0.0195$ & 4.0501 & $\pm0.0091$ & 4.0400 \\
\midrule
$\eta_b(1S)$     & 9.3992 & $\pm0.0107$ & 9.3956 & $\pm0.0074$ & 9.3987 \\
$\Upsilon(1S)$   & 9.4598 & $\pm0.0101$ & 9.4624 & $\pm0.0056$ & 9.4604 \\
$h_b(1P)$        & 9.8997 & $\pm0.0097$ & 9.9089 & $\pm0.0059$ & 9.8993 \\
$\chi_{b0}(1P)$  & 9.8686 & $\pm0.0073$ & 9.8769 & $\pm0.0053$ & 9.8594 \\
$\chi_{b1}(1P)$  & 9.8945 & $\pm0.0089$ & 9.9035 & $\pm0.0058$ & 9.8928 \\
$\chi_{b2}(1P)$  & 9.9090 & $\pm0.0107$ & 9.9185 & $\pm0.0060$ & 9.9122 \\
$\eta_b(2S)$     & 9.9875 & $\pm0.0095$ & 9.9901 & $\pm0.0070$ & 9.9990 \\
$\Upsilon(2S)$   & 10.0110 & $\pm0.0075$ & 10.0142 & $\pm0.0074$ & 10.0234 \\
$\Upsilon(3S)$   & 10.3578 & $\pm0.0175$ & 10.3378 & $\pm0.0118$ & 10.3551 \\
\bottomrule
\end{tabular}
\end{table*}


\subsection{Correlations among predicted observables}
\begin{figure*}[p]
\centering
\includegraphics[width=\textwidth,height=185mm,keepaspectratio]{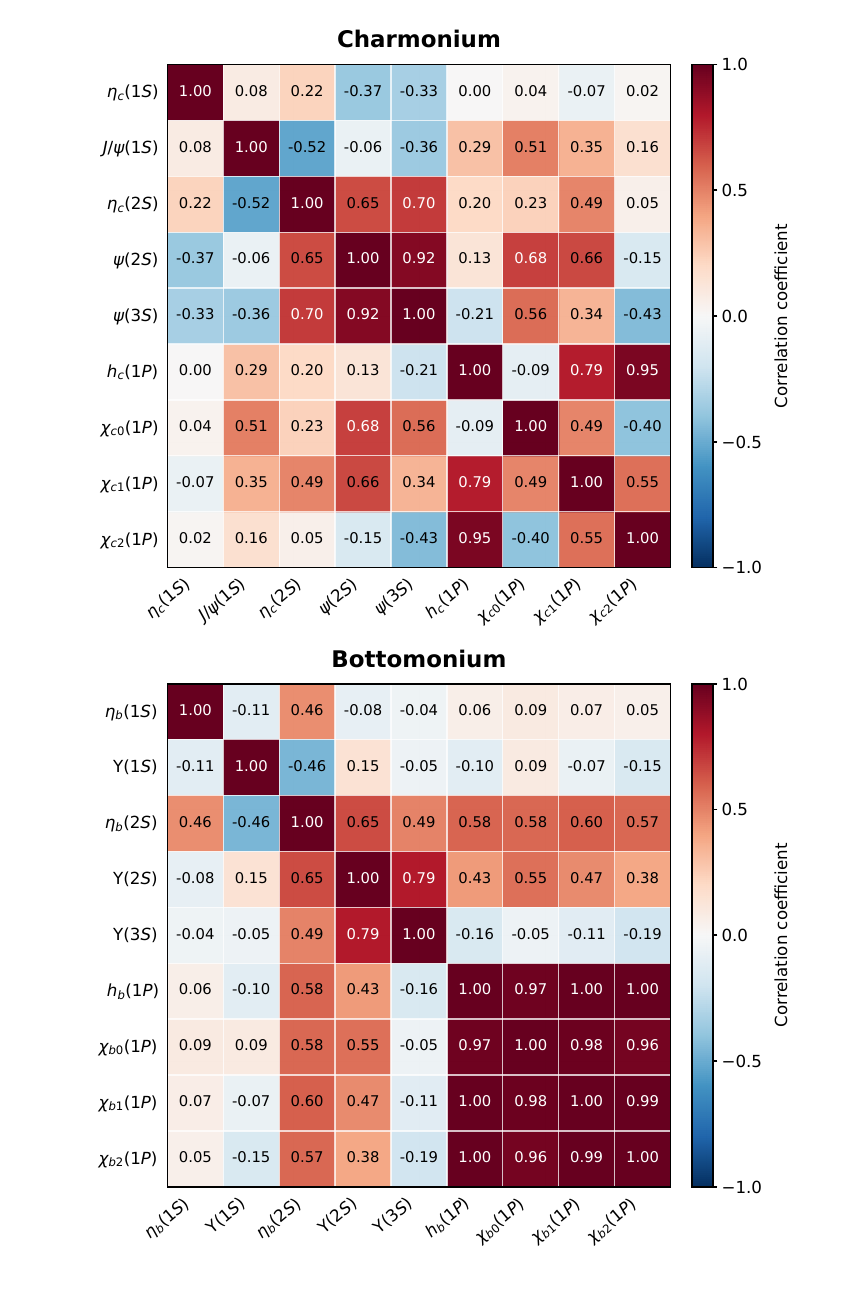}
\caption{Mass-correlation matrices from the unchanged production Cornell correlated ensembles for charmonium (top) and bottomonium (bottom). The diverging scale covers $[-1,1]$; blue and red cells represent negative and positive correlations, respectively. Annotations are rounded to two decimal places}
\label{fig:correlations}
\end{figure*}

The predicted masses are neither independent nor uniformly positively correlated (Fig.~\ref{fig:correlations}). At the production scale off-diagonal coefficients range from $-0.52$ to 0.95 in charmonium and from $-0.46$ to nearly unity in bottomonium. Consequently covariance can either reduce or enlarge a particular splitting uncertainty. The clearest reduction in Table~\ref{tab:bootsplit} is for $M(\chi_{b2})-M(\chi_{b0})$, whose correlated spread is 4.3 MeV rather than the 13.0 MeV zero-covariance value; other differences change less or in the opposite direction.

\subsection{Wavefunction-observable sensitivity}
The origin-only full-covariance samples in Table~\ref{tab:wfunc} propagate $|R(0)|^2$, $f^{\rm QCD}$, and $r_{\rm RMS}$ using a regular spin-averaged S-wave solution for each accepted parameter vector. The quoted radius belongs to that auxiliary solution; it is distinct from the state-dependent singlet and triplet radii in Table~\ref{tab:wf}. The vector-current decay observable combines the regular origin amplitude with the sampled finite-cutoff triplet mass. These are defined model observables and do not include uncertainty from the spin dependence omitted in the common-wavefunction approximation. At the production scale, the relative sample standard deviations are 8.0\%, 4.0\%, and 1.4\% for charmonium and 10.9\%, 5.5\%, and 2.1\% for bottomonium, respectively. Both production samples contain 1000 new origin-only draws and are separate from the historical mass ensembles.

\begin{table}[tbp]
\centering
\caption{Cornell mass-splitting propagation at the production reference
scale (MeV).  $\sigma_{\rm corr}$ is calculated directly from each paired
mass difference and retains the predicted covariance; $\sigma_{\rm uncorr}$
is the value obtained by setting that covariance to zero.}
\label{tab:bootsplit}
\setlength{\tabcolsep}{6pt}
\begin{tabular}{lccc}
\toprule
Splitting & Mean & $\sigma_{\rm corr}$ & $\sigma_{\rm uncorr}$ \\
\midrule
$J/\psi-\eta_c(1S)$          & 107.6 & 12.1 & 12.6 \\
$\psi(2S)-\eta_c(2S)$        & 41.3 & 6.3 & 10.7 \\
$\psi(2S)-J/\psi$            & 581.3 & 11.5 & 11.1 \\
$\chi_{c1}-\chi_{c0}$        & 94.6 & 5.8 & 7.8 \\
$\chi_{c2}-\chi_{c0}$        & 135.3 & 12.6 & 10.7 \\
\midrule
$\Upsilon(1S)-\eta_b(1S)$    & 60.6 & 15.5 & 14.7 \\
$\Upsilon(2S)-\Upsilon(1S)$  & 551.2 & 11.6 & 12.6 \\
$\Upsilon(3S)-\Upsilon(1S)$  & 898.0 & 20.6 & 20.2 \\
$\chi_{b2}-\chi_{b0}$        & 40.5 & 4.3 & 13.0 \\
\bottomrule
\end{tabular}
\end{table}

\begin{table}[tbp]
\centering
\caption{Cornell origin-observable sensitivity at the 10 MeV reference scale, from $N=1000$ new independent draws per system using the historical local covariance at the frozen center. These origin-only samples are distinct from the historical paired mass samples. The regular spin-averaged auxiliary $1S$ solution supplies $|R(0)|^2$ and its RMS radius. The vector-current decay observable combines that origin amplitude with the sampled triplet mass from the retained finite-cutoff spectrum. The radius is therefore distinct from the state-dependent singlet and triplet radii in Table~\ref{tab:wf}. The displayed $\sigma$ is the empirical sample standard deviation; it is not a calibrated confidence uncertainty.}
\label{tab:wfunc}
\small
\setlength{\tabcolsep}{3pt}
\begin{tabular}{lccc}
\toprule
Observable & Mean & $\sigma$ & \shortstack{Relative\\$\sigma$ (\%)} \\
\midrule
$|R(0)|^2_{1S}$ ($c\bar c$) (GeV$^3$) & 1.395 & 0.111 & 8.0 \\
$f^{\rm QCD}_{1S}$ ($c\bar c$) (MeV) & 409.1 & 16.3 & 4.0 \\
$r_{\rm RMS,1S}$ ($c\bar c$) (fm) & 0.402 & 0.006 & 1.4 \\
$|R(0)|^2_{1S}$ ($b\bar b$) (GeV$^3$) & 9.708 & 1.062 & 10.9 \\
$f^{\rm QCD}_{1S}$ ($b\bar b$) (MeV) & 782.4 & 42.9 & 5.5 \\
$r_{\rm RMS,1S}$ ($b\bar b$) (fm) & 0.222 & 0.005 & 2.1 \\
\bottomrule
\end{tabular}
\end{table}


\section{Controlled comparison checks}\label{sec:controlled}
The baseline scores above mix a chosen local sensitivity distribution with historical calibration choices. We now test those two assumptions separately: first by holding the empirical score marginals fixed, and then by replacing the unequal historical calibrations with independent fits on common data. The new fits do not overwrite any baseline spectrum or propagated ensemble.
\subsection{Sensitivity to the cross-model pairing}
\label{sec:pairing-sensitivity}

The shared fractional parameter displacement specifies a cross-model dependence
that is not estimated by the separate local Hessians. To quantify its influence,
we hold fixed the $N=1000$ Cornell and screened score values from each paired
file and vary only their association. The screened values here are the screened
members of that paired ensemble, not the separate two-parameter screened
marginal ensemble. No mass is recalculated. The benchmark scores retain the
full-precision reporting targets and the Hessian-set scores retain their
original calibration targets.

Write $c_i=\mathrm{SSR}_{C,i}$ and $s_i=\mathrm{SSR}_{S,i}$. For any permutation
$\pi$, the differences are $d_i^{\pi}=s_{\pi(i)}-c_i$, so
\begin{equation}
 \overline{d^{\pi}}=\bar s-\bar c.
 \label{eq:pairing-invariant-mean}
\end{equation}
Equation~\eqref{eq:pairing-invariant-mean} shows that the mean difference is independent of the pairing; its distributional quantiles and
negative fraction generally do. We compare the prescribed pairing with the
empirical independent product, formed by all $N^2$ differences $s_j-c_i$.
These $10^6$ values are an exact enumeration of that product measure, not
$10^6$ independent observations. Sorting both score lists in the same or
opposite direction additionally gives the minimum and maximum attainable
variance of $d^{\pi}$, respectively, which is the classical rearrangement
result for fixed marginals~\cite{ref36}. These variance bounds do not in general
extremize the negative fraction.

We obtain the exact attainable bounds on
$f^{\pi}=N^{-1}\sum_i\mathbf 1(s_{\pi(i)}<c_i)$ by threshold matching. The
maximum pairs each ascending Cornell score, when possible, with the smallest
unused screened score strictly below it. For the minimum, we instead maximize
the complementary matches $s_j\ge c_i$. The ordered threshold sets make these
greedy matchings optimal; unmatched entries complete the permutation. Equality
is consistently counted as nonnegative. Both extremizing permutations were constructed explicitly, and the algorithm
was verified against exhaustive small examples with ties. These bounds describe arbitrary associations of the fixed
empirical score marginals; they do not assert that all such associations can
arise from a physically justified joint parameter distribution.

At the 10 MeV scale, independent pairing changes the benchmark negative fraction
from 0.764 to 0.683 for charmonium and from 0.241 to 0.336 for bottomonium
(Table~\ref{tab:pairing-sensitivity}). The exact ranges are $[0.259,1.000]$ and
$[0.018,0.712]$, respectively. Both Hessian-set ranges also straddle one half.
Thus none of the four production-scale majority directions is fixed by the
empirical score marginals alone. The invariant means are
$-660$ and $+223\,\mathrm{MeV}^2$ for the charmonium benchmark and Hessian
sets, and $+672$ and $+653\,\mathrm{MeV}^2$ for bottomonium. Their signs
retain the charmonium state-set reversal under every re-pairing.

The 5 MeV ranges all lie on one side of one half: the charmonium benchmark
has $f_{\min}=0.628$, while the charmonium Hessian set has $f_{\max}=0.478$;
bottomonium has $f_{\max}=0.357$ and 0.288. At 20 MeV, all four ranges straddle
one half. This test separates a pairing-invariant mean-score statement
from a pairing-dependent draw-fraction statement. It measures an additional
sensitivity of the frozen comparison and supplies neither a hypothesis test
nor a replacement for a common calibration or a physical joint uncertainty
model.

\begin{table*}[t]
\centering
\caption{Dependence sensitivity at the 10 MeV reference scale. $f_{\rm pair}$ uses the prescribed pairing; $f_{\rm ind}$ uses all $10^6$ cross-pairs from its two empirical score marginals. $[f_{\min},f_{\max}]$ is the exact attainable range over all one-to-one re-pairings. The mean difference is invariant under re-pairing. These are descriptive sensitivity quantities, not model probabilities.}
\label{tab:pairing-sensitivity}
\small
\begin{tabular}{llrrrr}
\toprule
System & Set & $f_{\rm pair}$ & $f_{\rm ind}$ & $[f_{\min},f_{\max}]$ & $\langle\Delta\mathrm{SSR}\rangle$ \\
 & & & & & (MeV$^2$) \\
\midrule
$c\bar c$ & Benchmark & 0.764 & 0.683 & $[0.259,1.000]$ & $-660$ \\
$c\bar c$ & Hessian & 0.324 & 0.327 & $[0.004,0.715]$ & $+223$ \\
$b\bar b$ & Benchmark & 0.241 & 0.336 & $[0.018,0.712]$ & $+672$ \\
$b\bar b$ & Hessian & 0.220 & 0.309 & $[0.011,0.683]$ & $+653$ \\
\bottomrule
\end{tabular}
\end{table*}


\subsection{Matched calibration and retrospective extrapolation}
\label{sec:matched-calibration}
To test whether the historical preference survives equal calibration, we
independently refit $m_Q,\alpha_s,b,\sigma_g$ in both Hamiltonians to the
same eight charmonium and seven bottomonium states listed in the sensitivity
fit sets, using the full-precision 2026 PDG central masses. The objective is
$S(\boldsymbol\theta)=\sum_{i\in{\cal T}}[M_i(\boldsymbol\theta)-M_i^{\rm ref}]^2$
in MeV$^2$, with equal weights. It is a descriptive least-squares criterion,
not an experimental likelihood. Both models use the same radial domain,
$R_{\rm start}=0.001$ GeV$^{-1}$, and the same spin-integration cutoff
$r_{\rm spin}=0.001$ GeV$^{-1}$ and fixed spin multipliers. This common-fit
spin cutoff is distinct from the $r_{\rm spin}=0.02$ GeV$^{-1}$ used in the
historical Hessian propagation. The screened model additionally varies $\mu\geq0$, and its
$\mu=0$ endpoint reproduces Cornell exactly. No historical ensemble is
reused as a distribution for these new fitted parameters.

\begin{figure*}[t]
\centering
\includegraphics[width=\textwidth]{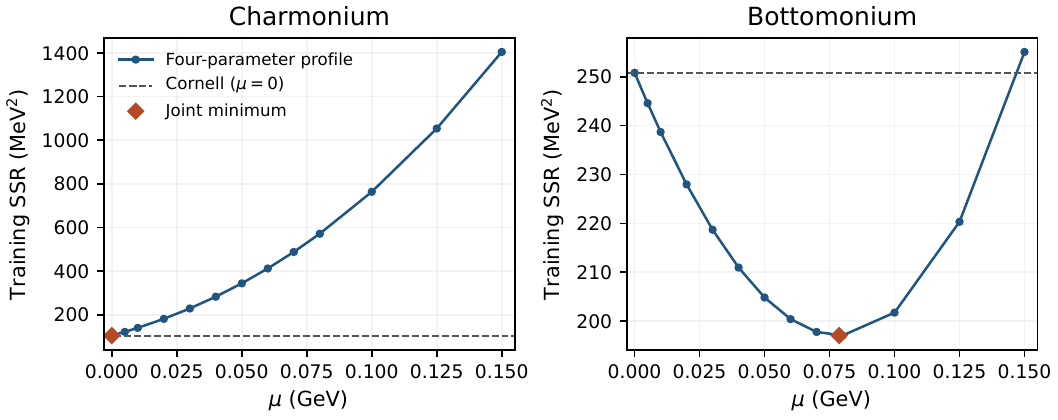}
\caption{Common-state, four-parameter training-SSR profiles versus screening
mass, using 2500 radial points and a common spin cutoff
$r_{\rm spin}=0.001$ GeV$^{-1}$. Dashed lines mark
the Cornell endpoint; diamonds show the coarse-grid joint minima. The
reported parameter sets and RMS residuals use 8000-point refinements.
These are deterministic loss profiles, not confidence curves}
\label{fig:matched-profile}
\end{figure*}

The search bounds are $1.1\leq m_c\leq2.0$ GeV,
$4.2\leq m_b\leq5.3$ GeV, $0.1\leq\alpha_s\leq0.9$,
$0.05\leq b\leq0.50$ GeV$^2$, $0.3\leq\sigma_g\leq6.0$ GeV, and
$0\leq\mu\leq0.15$ GeV. Three Cornell starts, two starts at each of 13 fixed
screening masses, and separated joint-fit starts test optimizer consistency.
The profiles in Fig.~\ref{fig:matched-profile} use 2500 radial points. The selected solutions are
refined with 8000 points. The exact Cornell endpoint is explicitly included
among the screened candidates, avoiding an artificial positive-$\mu$
minimum from termination near the parameter boundary. Finite multistart searches do not prove global optimality.

\begin{table*}[t]
\centering
\caption{Fresh matched calibration with the adopted spin convention.
Mass parameters $m_Q,\sigma_g,\mu$ are in GeV and $b$ in GeV$^2$;
$\alpha_s$ is dimensionless. $R_{\cal T}$ and $R_{\cal H}$ are RMS mass
residuals in MeV for the common training and retrospective withheld sets.
The withheld counts are two for charmonium and seven for bottomonium.
Extra parameter digits facilitate numerical reproduction and do not represent fitted uncertainties. These parameter sets and residuals are distinct from the historical frozen
spectra and sensitivity ensembles.}
\label{tab:matched-calibration}
\small
\begin{tabular}{lrrrrrrr}
\toprule
System/model & $m_Q$ & $\alpha_s$ & $b$ & $\sigma_g$ & $\mu$ & $R_{\cal T}$ & $R_{\cal H}$\\
\midrule
$c\bar c$ / Cornell & 1.474842 & 0.542588 & 0.145889 & 1.116366 & 0.000000 & 3.624 & 47.245\\
$c\bar c$ / Screened & 1.474842 & 0.542588 & 0.145889 & 1.116366 & 0.000000 & 3.624 & 47.245\\
$b\bar b$ / Cornell & 4.751329 & 0.357461 & 0.189698 & 3.020827 & 0.000000 & 5.984 & 24.743\\
$b\bar b$ / Screened & 4.705985 & 0.335097 & 0.244839 & 3.275302 & 0.078704 & 5.304 & 15.606\\
\bottomrule
\end{tabular}
\end{table*}


Table~\ref{tab:matched-calibration} gives the fitted parameters and the training and withheld RMS residuals. The common charmonium fit selects the exact $\mu=0$ endpoint, with
$S=105.04$ MeV$^2$ and RMS $3.624$ MeV in both models. Thus the historical
nonzero screening choice is not supported by this common low-lying-state
calibration. Its retrospective $\psi(4040)$ as $3\,{}^3S_1$ and
$\psi(3770)$ as $1\,{}^3D_1$ counterparts have RMS $47.25$ MeV.
Additional $\chi_{c2}(3930)$ as $2\,{}^3P_2$ and $\psi(4415)$ as
$4\,{}^3S_1$ assignments give RMS $41.83$ MeV. These discrepancies
show the limitations of the adopted single-channel description and conditional
spectroscopic assignments without identifying which omitted effect dominates; the test does not establish a universal
screening improvement across flavors.

For bottomonium the common-data screened minimum occurs at
$\mu=0.07870$ GeV and lowers training SSR from $250.69$ to
$196.94$ MeV$^2$. The retrospective withheld set contains $h_b(1P)$,
$h_b(2P)$, $\chi_{b0,b1,b2}(2P)$, $\Upsilon_2(1D)$ and $\Upsilon(4S)$;
its RMS changes from $24.74$ to $15.61$ MeV. All these states were already
known in the historical project, so this is an explicitly retrospective
extrapolation check, not a blinded prediction test. In particular, $h_b(1P)$ is tied by the model to the fitted $\chi_{bJ}(1P)$ centroid and supplies no independent radial-level constraint. The tentative
$\eta_b(2S)$ does not enter either the matched training or primary withheld
set. The six subthreshold withheld states alone have RMS
$6.26$ and $5.14$ MeV; the
$\Upsilon(4S)$ residual changes from $+63.64$ to $+39.32$ MeV. Therefore
much of the total withheld-SSR reduction comes from this above-open-flavor
state, whose resonance dynamics are outside the single-channel model.
Secondary $\chi_{b1}(3P)$ and $\chi_{b2}(3P)$ residuals change from
$(+33.23,+35.63)$ to $(+18.06,+17.59)$ MeV, supporting a descriptive
improvement in the upper spectrum while leaving appreciable discrepancies.

Numerically, all scored masses change by less than $0.0011$ MeV between
8000 and 16000 radial points at the final parameters. Extending the box by
50\% at matched radial resolution changes them by less than $2\times10^{-7}$
MeV. At exact $\mu=0$, matched Cornell and screened masses agree identically.
Every screened training state in the positive-$\mu$ profiles and every
scored final screened state lies below the model continuum threshold,
$2m_Q+b/\mu$; none of these comparisons uses a finite-box continuum
pseudostate. Being bound below this model asymptote does not remove physical
open-flavor decay channels.

Finally, a controlled bottomonium spin-convention variation replaces only
the scalar-confinement contribution to the spin--orbit term,
$-b e^{-\mu r}/(m_Q^2r)$, by the minimal scalar Breit--Fermi coefficient
$-b e^{-\mu r}/(2m_Q^2r)$, with the corresponding Cornell limit and all
other factors unchanged. Repeating the common-data fits shifts the screened
minimum to $\mu=0.11706$ GeV. Cornell/screened training RMS values become
$4.860/2.875$ MeV, and withheld RMS values become $24.75/10.92$ MeV.
The change in fitted $\mu$ demonstrates its sensitivity to the spin-Hamiltonian convention. Screening is therefore a
conditional phenomenological description here, rather than a uniquely
measured string-breaking scale. Neither the profiled objective nor these
convention variations define a confidence interval or a model-selection
significance.


\section{Extended radial calibrations and decay checks}\label{sec:phaseb}
Screened-potential studies of higher bottomonia and vector charmonia have used masses and decay channels to test competing resonance assignments~\cite{revwang18,revwang19,revwang20}. Mixing and open-charm dynamics are reviewed by Bai et al.~\cite{revbai}. Recent work also examines the termination of radial sequences in screened heavy quarkonia and mixed-flavour mesons~\cite{revzhangQQ,revzhangMix}. Here we test how the inferred screening mass changes when the fit includes or withholds specific vector candidates.

The extended fits vary the heavy-quark mass, Coulomb coupling, string tension and smearing parameter. The screened model also varies $\mu\geq0$. Protocols 03 and 07 share the string tension between the two flavours. The regular-boundary calculation evaluates 108 levels per flavour and model through $6S$ and $L=4$. For each populated mass the numerical tables record binding, wall sensitivity and the mass change under a $1.5$-fold box enlargement through a combined status and a separate mass shift. A failed entry denotes an unresolved numerical level. It does not establish the absence of an experimental resonance.

Table~\ref{tab:radial-protocols} identifies the upper vector levels used to constrain each fit. Supplementary Fig.~S4 compares radial wavefunctions from protocols 02 and 07. Supplementary Fig.~S5 shows absolute mass residuals for selected extended fits.

\begin{table*}[tbp]
\centering
\caption{Upper vector levels in the eight calibrations. The charmonium extensions include $\psi(4040)$ as $3S$. For bottomonium the candidate $5S$ and $6S$ levels are $\Upsilon(10860)$ and $\Upsilon(11020)$. A dash denotes a flavour absent from a protocol. The last column records the selected upper-vector extrapolations discussed here.}
\label{tab:radial-protocols}
\small
\begin{tabular}{cllll}
\toprule
Protocol & Charmonium training & Bottomonium training & Tension $b$ & Selected withheld vectors\\
\midrule
01 & Through $2S$ & Through $3S$ & Separate & $\psi(4040),\ \psi(4415),\ \Upsilon(4S)$\\
02 & $\psi(4415)=4S$ & Through $6S$ & Separate & ---\\
03 & As in 02 & Through $6S$ & Shared & ---\\
04 & --- & Through $6S$ & Free & ---\\
05 & $\psi(4415)=5S$ & --- & Free & $\psi(4230)$\\
06 & $\psi(4230)=4S,\ \psi(4415)=5S$ & --- & Free & ---\\
07 & As in 06 & Through $6S$ & Shared & ---\\
08 & --- & Through $4S$ & Free & $\Upsilon(10860),\ \Upsilon(11020)$\\
\bottomrule
\end{tabular}
\end{table*}

\begin{figure*}[tbp]
\centering
\includegraphics[width=\textwidth]{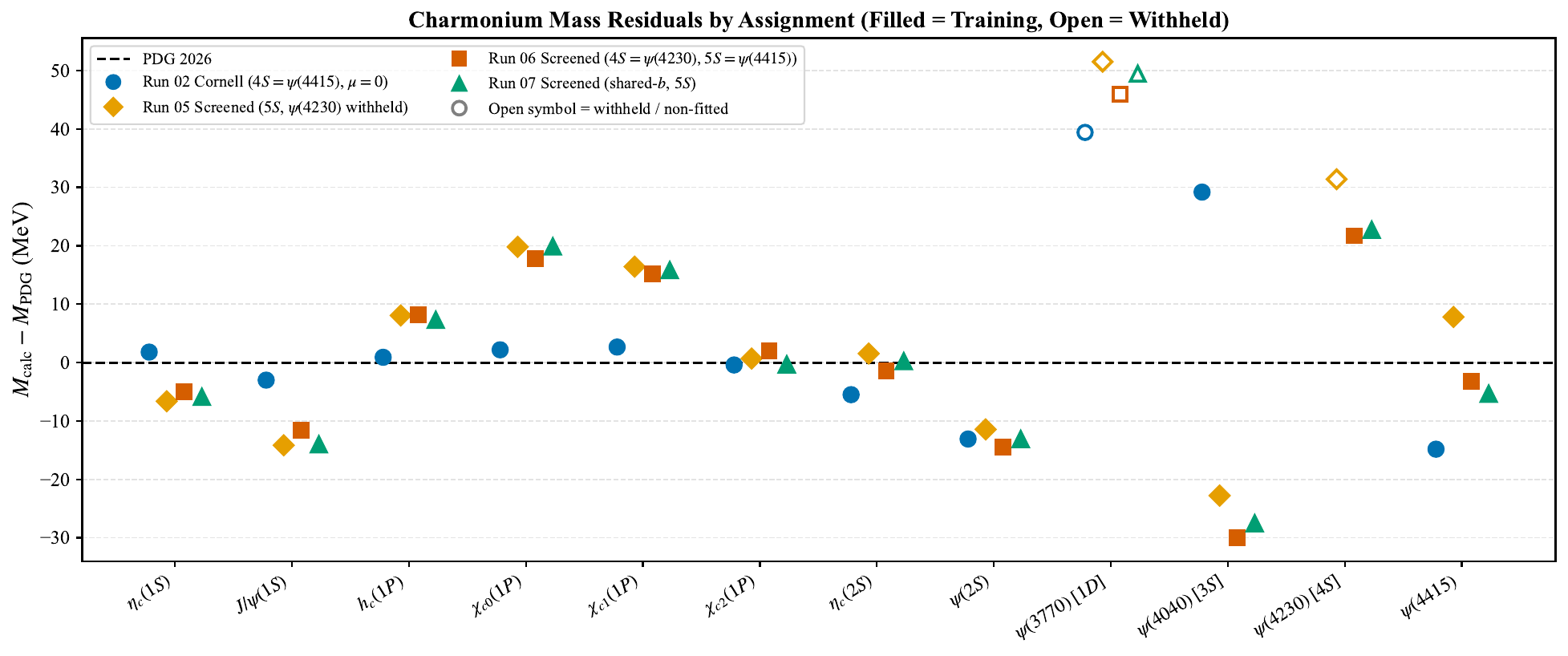}
\caption{Radial-assignment dependence of signed charmonium mass residuals. Protocol 02 compares $\psi(4415)$ to $4S$. Protocols 05--07 compare it to $5S$. The open protocol 05 marker for $\psi(4230)$ gives its retrospective residual.}\label{fig:revision-charm}
\end{figure*}

In charmonium, fitting $\psi(4415)$ as $4S$ gives a training RMS of 11.39 MeV for both potentials with $\mu=0$ (protocol 02). Assigning $\psi(4415)$ to $5S$ and including $\psi(4230)$ as $4S$ gives 32.01 and 14.67 MeV for Cornell and screened, respectively, with $\mu=0.11291$ GeV (06). When $\psi(4230)$ is withheld (05), its signed residual is $+8.73$ MeV for Cornell and $+31.39$ MeV for screened. Figure~\ref{fig:revision-charm} shows which assignments entered each comparison.

\begin{figure*}[tbp]
\centering
\includegraphics[width=\textwidth]{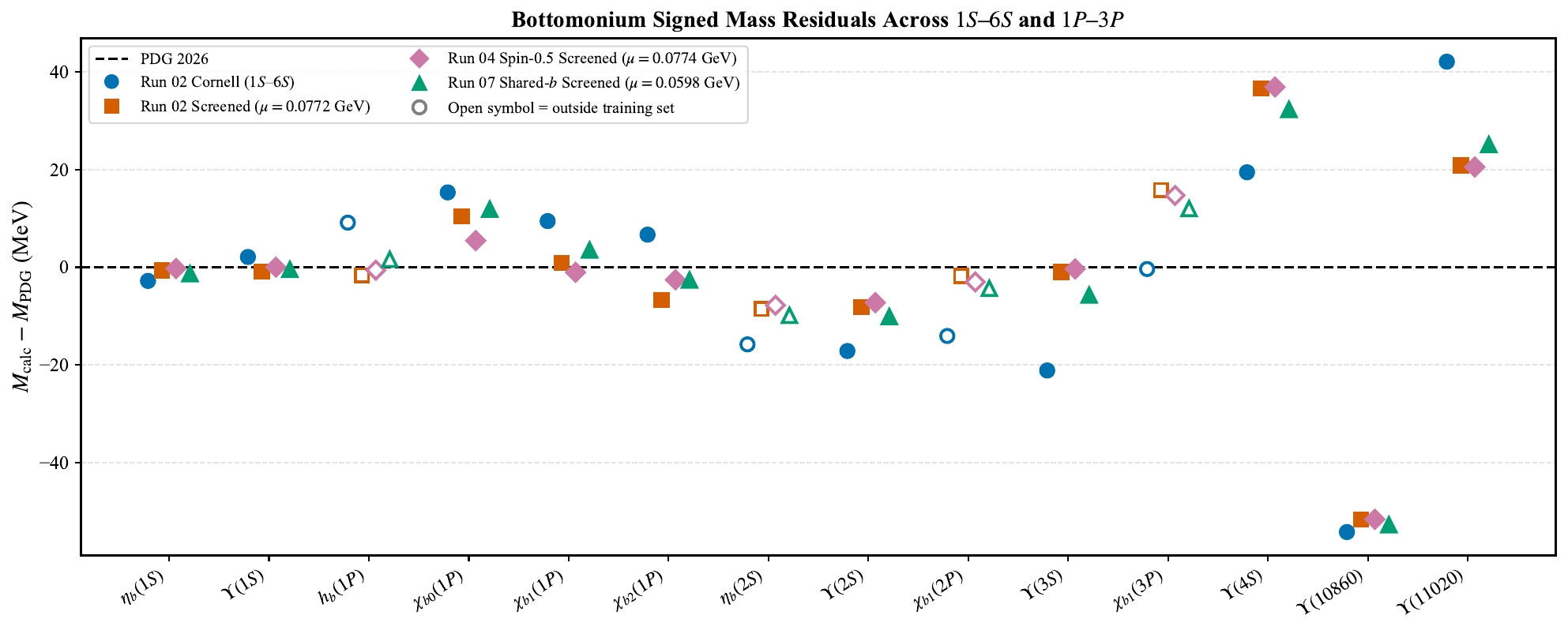}
\caption{Bottomonium residuals for protocols 02, 04 and 07. Open markers denote points outside the corresponding training set. The two highest vector resonances are candidate $5S$ and $6S$ assignments.}\label{fig:revision-bottom}
\end{figure*}

\begin{figure*}[tbp]
\centering
\includegraphics[width=\textwidth]{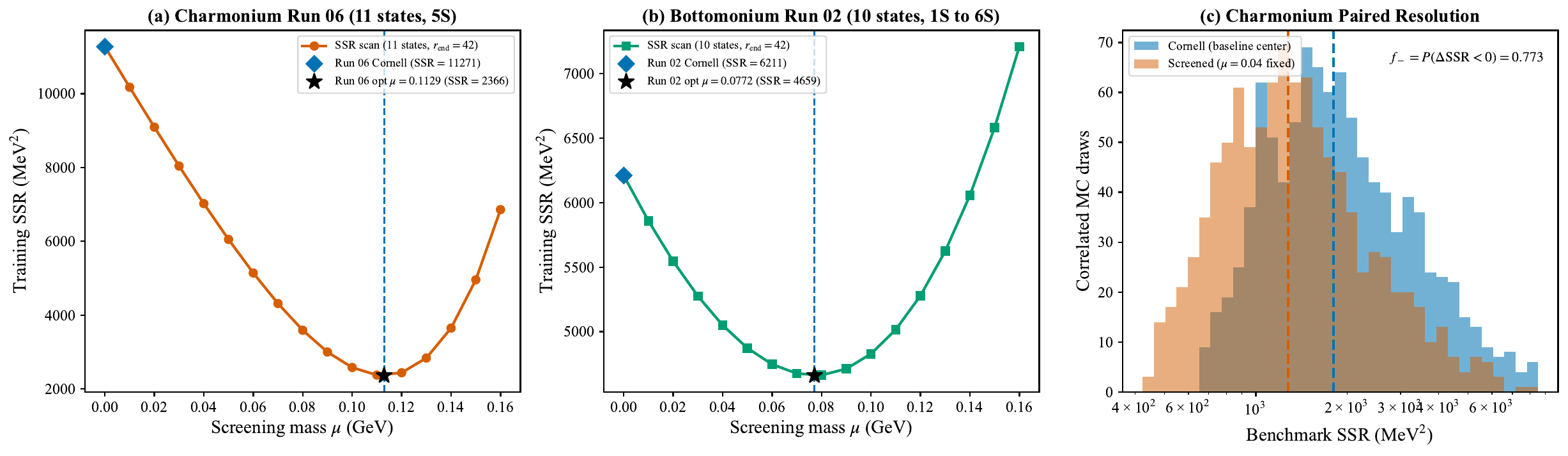}
\caption{Numerical training SSR scans on 2,047 interior points, with four parameters refitted at each sampled $\mu$ using the bounds of the indicated calibration. Every displayed optimum passed its training-state binding and two-box tests at 24,575 points in the original box. The markers give the saved calibration fits. Panel (c) shows a separate 10 MeV charmonium run with $r_{\min}=0$. Figure~\ref{fig:screening_scan}(c) uses the original finite-cutoff ensemble. The scans describe objective variation without a confidence-level calibration.}\label{fig:revision-scan}
\end{figure*}

\begin{figure*}[tbp]
\centering
\includegraphics[width=\textwidth]{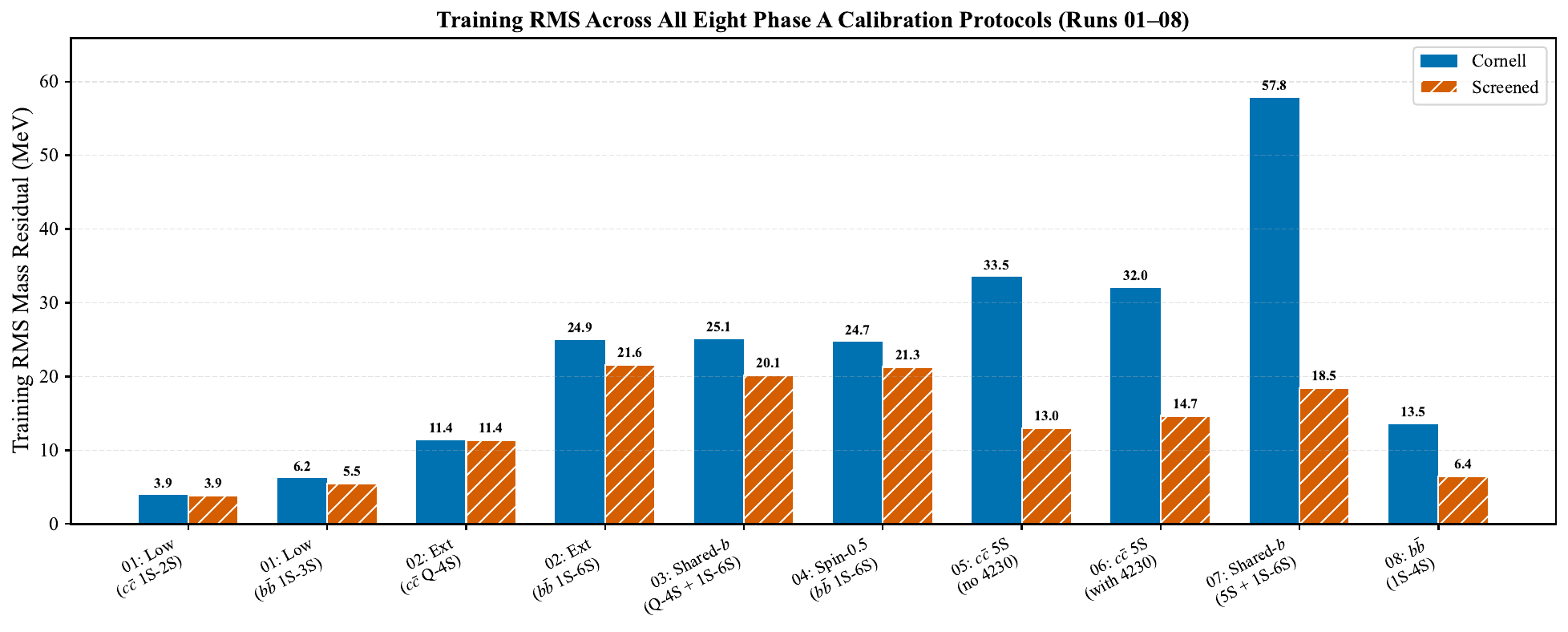}
\caption{Cornell and screened training RMS for the eight protocols. Each pair of bars uses identical targets and radial assignments. The shared-tension entries pool both flavours.}\label{fig:revision-rms}
\end{figure*}

Figure~\ref{fig:revision-bottom} shows the bottomonium residuals for protocols 02, 04 and 07. In bottomonium, including candidates through $6S$ gives $\mu=0.07715$ GeV (02). Repeating this extended fit with half the phenomenological scalar spin--orbit coefficient gives $0.07735$ GeV (04). The larger change reported for the earlier low-state fit therefore depends on the training set. Training through $4S$ gives $\mu=0.16568$ GeV (08). The screened residuals for the withheld $\Upsilon(10860)$ and $\Upsilon(11020)$ are $-126.73$ and $-105.81$ MeV, compared with $-54.28$ and $+42.90$ MeV for Cornell. These extrapolations limit the inference that can be drawn from a lower training RMS. Figure~\ref{fig:revision-scan} shows how the training SSR varies with $\mu$ in protocols 06 (charmonium) and 02 (bottomonium). Figure~\ref{fig:revision-rms} compares the two potentials on the training targets of each protocol. In protocol 07 the two screened fits share $b=0.22271\,\mathrm{GeV}^2$ and give $\mu=0.11776$ and $0.05983$ GeV for charmonium and bottomonium, respectively. This fit illustrates the range of screening masses compatible with a common tension under the stated assignments.

\begin{figure*}[tbp]
\centering
\includegraphics[width=\textwidth]{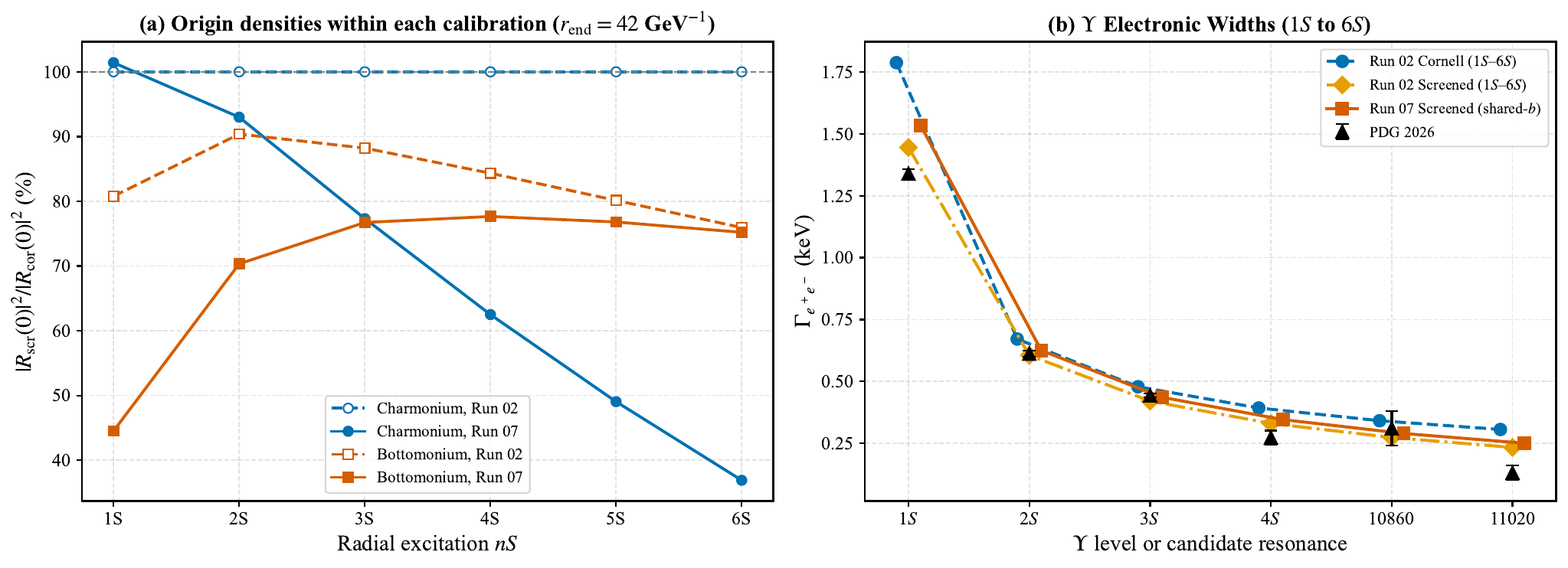}
\caption{Left, screened-to-Cornell vector-channel auxiliary origin-density ratios within each calibration. Each potential is refitted, so the ratio includes changes in the common parameters. Right, predicted NLO electronic widths and PDG electronic-width references for bottomonium. The $4S$, 10860 and 11020 points use the dedicated PDG averages~\cite{ref24}.}\label{fig:revision-decay}
\end{figure*}

At charmonium $6S$, the origin-density ratio in Fig.~\ref{fig:revision-decay} is 100\% in protocol 02 and 36.9\% in protocol 07. The latter also changes the string-tension constraint and the charmonium assignments. For the separate Monte Carlo calculation in Fig.~\ref{fig:revision-scan}(c), we recompute the Cornell covariance at the historical parameter centres using the regular boundary, no inner spin cutoff and the reporting masses as targets. We hold the historical screening masses fixed. The screened draws share $m_Q$ and the smearing parameter and inherit fractional shifts in the coupling and tension. Its sample quantiles describe that prescription. They cannot be used as errors on the fitted $\mu$ values.

In the extended calculation at the historical Cornell parameters, the $J/\psi$ three-gluon NLO prediction is 535.35 keV, compared with a measured total of $92.6\pm1.7$ keV and a derived three-gluon reference of $59.36\pm1.43$ keV~\cite{ref24}. The reference error assumes independent total width and branching fraction. Using the regular-origin $\eta_c(1S)$ mass gives two-gluon widths of 54.09 MeV at LO and 83.84 MeV at NLO. Section~\ref{sec:annihilation} uses the finite-cutoff mass. The measured total is $30.0\pm0.5$ MeV. The NLO $J/\psi$ three-photon width is $-0.003258$ keV. These values expose the limits of the fixed-order prescription~\cite{ref21} at $\alpha_s^{\rm dec}=0.36$ for charm. The potential coupling enters the wavefunction separately. A negative truncation or a predicted partial width larger than the measured total cannot supply a physical branching-fraction estimate.

For $\eta_b(1S)$, the PDG total width is $10^{+5}_{-4}$ MeV~\cite{ref24}. With $\alpha_s^{\rm dec}=0.22$, the historical Cornell two-gluon partial width is 14.09 MeV at LO and 18.43 MeV at NLO. The LO result lies within the quoted experimental range, although it exceeds the central value. Across the five bottomonium parameter sets in the decay table, the NLO two-gluon widths span 16.68--20.65 MeV. All five exceed 15 MeV, the measured central value plus its upper error. This comparison diagnoses the fixed-order approximation. The spread across parameter sets does not quantify a theoretical confidence interval.

The two screened fits that assign $\psi(4230)$ to $4S$ use its measured total width of $51\pm7$ MeV for the partial-width check~\cite{ref24}. For the electronic partial widths, the PDG listing gives an estimate of $0.86\pm0.07$ keV for $\psi(4040)$ and lists a BES2 measurement of $0.35\pm0.12$ keV for $\psi(4415)$~\cite{ref24}. Supplementary Table~S3 summarises these width inputs and the $\eta_b(1S)$ total width. Each comparison follows the resonance assignment of its calibration.

Dipion transitions probe additional dynamics. For example, the charged-dipion branching fractions and total widths in the PDG snapshot give $101.91\pm3.28$ keV for $\psi(2S)\to J/\psi\,\pi^+\pi^-$ and $5.71\pm0.48$ keV for $\Upsilon(2S)\to\Upsilon(1S)\,\pi^+\pi^-$, using independent-error propagation~\cite{ref24}. A QCD multipole prediction requires an intermediate-state propagator and a light-hadron matrix element~\cite{revkuang}. The singlet electromagnetic E1 overlap calculated here does not determine either quantity.

\FloatBarrier

\section{Discussion}\label{sec:discussion}
The new controls distinguish three sources of a residual ranking. At frozen parameter points, adding a high-lying vector state can reverse the charmonium ranking. For fixed score marginals, changing the cross-model dependence changes the negative draw fraction, while the mean SSR difference is invariant. Finally, fitting both models on the same low-state calibration data removes the historical asymmetry and selects the Cornell endpoint for charmonium. These findings explain why a smaller baseline benchmark SSR cannot by itself establish a physical screening preference.

Bottomonium does show a descriptive improvement under matched calibration. The training RMS falls from 5.98 to 5.30 MeV, while the six subthreshold withheld levels improve from 6.26 to 5.14 MeV. Including $\Upsilon(4S)$ makes the seven-level RMS reduction much larger, from 24.74 to 15.61 MeV. The remaining $39.32$ MeV discrepancy for that resonance is substantial. Its role must stay visible because a single-channel bound-state energy omits the open-flavour dynamics relevant to its measured mass.

The spin-convention control further limits interpretation. Replacing the doubled scalar spin--orbit coefficient by the minimal pure-scalar value changes the fitted bottomonium screening mass from 0.07870 to 0.11706 GeV. The spectrum constrains the combined effective Hamiltonian, so a fitted saturation scale cannot be isolated from assumptions about its spin structure in this calculation. The observed stability or instability of a particular score is the result, rather than a universal assignment of one potential as the preferred dynamics.

\subsection{Limitations}
The nonrelativistic, single-channel Hamiltonian omits relativistic and open-flavour coupled-channel effects~\cite{ref17,ref33}. The spin multipliers, common S-wave origin approximation and fixed decay couplings introduce further conditional choices. The regular-origin correction addresses an auxiliary numerical bias; it does not improve every decay comparison or quantify omitted current-matching and relativistic effects. Several decay widths disagree substantially with data. Neither numerical reproduction nor the parameter-sensitivity bands corrects those model deficiencies, and the bands are not total theory errors.

The historical covariance is the curvature of a chosen sensitivity objective about adopted points, not the covariance of a globally optimized likelihood. The positive-domain restriction matters for the broadest bottomonium ensemble, and the weak smearing direction makes its Gaussian tails especially assumption dependent. Exact re-pairing bounds describe fixed empirical marginals; arbitrary extremizing score associations need not correspond to a physical joint parameter distribution. The new common fits resolve calibration asymmetry for their stated data, but they do not retroactively make the historical ensembles fit uncertainties.

The new least-squares objective uses equal weights without a calibrated model-discrepancy distribution. Its deterministic profiles therefore provide no confidence interval, $p$-value, Bayes factor or model probability. The search bounds and finite multistart checks do not prove global optimality. The low-state charmonium screening solution is a boundary point. The withheld comparisons are retrospective and contain conditional spectroscopic assignments, especially above open-flavour thresholds. A blinded prediction exercise and a statistical model for discrepancy would answer different questions.

The independent solver reproduces all 288 frozen central masses to within 0.0033 MeV at the stated numerical conventions, and the new calibrated mass checks are stable to 0.0011 MeV under grid refinement. These are numerical checks within the adopted radial boundary conditions. The regular auxiliary origin solution does not remove the finite inner-cut systematic of the retained physical spectrum. Changing that spectral convention would require consistent recalibration and uncertainty propagation; historical covariances cannot simply be transferred to new fit centers. The checks also do not certify an execution of every historical production draw.

\section{Conclusion}\label{sec:conclusion}
We have quantified how Cornell--screened heavy-quarkonium comparisons depend on state membership, calibration and the coupling between model fluctuations. The baseline correlated ensembles demonstrate state-set and reference-scale sensitivity. Exact empirical re-pairing bounds show that at the production 10 MeV scale the majority direction is not determined by either system's benchmark or Hessian-set score marginals alone, although the mean SSR difference is pairing invariant.

The low-state common-data calibrations select the Cornell endpoint for charmonium and a nonzero screened solution for bottomonium. Bottomonium's retrospective improvement persists when $\Upsilon(4S)$ is excluded, but is smaller; the charmonium extrapolations remain discrepant. Repeating the bottomonium fits with the minimal scalar spin--orbit coefficient changes the selected screening mass substantially. In the extended charmonium fits, assigning $\psi(4415)$ to $4S$ again gives $\mu=0$, while fitting $\psi(4230)$ as $4S$ and $\psi(4415)$ as $5S$ gives $\mu=0.113$ GeV. In the separate tests that withhold $\psi(4230)$ or the two upper bottomonium candidates, $\Upsilon(10860)$ and $\Upsilon(11020)$, Cornell gives the smaller absolute mass residual for each state. The fixed-order decay tests also expose limitations. At the historical Cornell parameters the $\eta_c(1S)$ and $\eta_b(1S)$ two-gluon and $J/\psi$ three-gluon NLO partial widths exceed the respective measured total-width central values, and the $J/\psi$ three-photon NLO width is negative. The analysis does not establish a universal confinement preference or a unique QCD screening length. A future statistical inference would require a justified discrepancy model and treatment of the missing dynamics, beyond repeating the existing local sensitivity ensembles.

\backmatter
\FloatBarrier
\begin{appendices}
\section{Spin--orbit normalisation}\label{app:spinorbit}
For a static potential split into vector and scalar pieces, $V=V_V+V_S$, the minimal Breit--Fermi reduction gives the spin--orbit interaction
\begin{equation}
 V_{LS}^{\rm BF}(r)=\frac{3V'_V(r)-V'_S(r)}{2m_Q^2r}\,\boldsymbol L\cdot\boldsymbol S .\label{eq:bf}
\end{equation}
With one-gluon exchange $V_V=-4\alpha_s/(3r)$ and purely scalar confinement $V_S=br$, Eq.~\eqref{eq:bf} yields
\begin{equation}
 V_{LS}^{\rm BF}(r)=\frac{1}{m_Q^2}\left(\frac{2\alpha_s}{r^3}-\frac{b}{2r}\right)\boldsymbol L\cdot\boldsymbol S .\label{eq:bfscalar}
\end{equation}
The confinement coefficient adopted in Eq.~\eqref{eq:spin-orbit} is $b/r$, twice the minimal value; the short-range coefficient is unchanged.

We retain the larger coefficient as an explicit phenomenological convention of the frozen model, not as a consequence of the minimal Breit--Fermi reduction. If a fraction $\epsilon$ of the linear confinement is assigned to the vector part, $V_V=-4\alpha_s/(3r)+\epsilon br$ and $V_S=(1-\epsilon)br$, the long-range coefficient in Eq.~\eqref{eq:bf} is $(4\epsilon-1)b/(2m_Q^2r)$. A positive vector admixture makes the pure-scalar term less negative and does not derive the adopted $-b/(m_Q^2r)$ coefficient. For charmonium the entire implemented spin--orbit term is additionally multiplied by $k_{LS}=1.35$, selected from the observed $\chi_{c1}-\chi_{c0}$ splitting. The charmonium P-wave fine structure is consequently a phenomenologically calibrated output rather than a parameter-free test of the Lorentz structure of confinement.

For bottomonium $k_{LS}=1$ is imposed. The doubled confinement coefficient enters with the opposite sign to the one-gluon-exchange term and reduces the net spin--orbit strength relative to Eq.~\eqref{eq:bfscalar}. The predicted $\chi_{bJ}(1P)$ splittings test the combined short- and long-range structure at this effective normalisation.

The common-data bottomonium refits with both scalar coefficients are reported in Section~\ref{sec:matched-calibration}; their different screening minima quantify this convention sensitivity. The tuned multipliers are held fixed in the historical propagation. The fine-structure bands therefore exclude uncertainty associated with this normalisation; it is a phenomenological input outside the propagated covariance.
\section{Finite empirical pairing bounds}
\setcounter{equation}{0}
\label{app:pairing-bounds}
Let $c_1,\ldots,c_N$ and $s_1,\ldots,s_N$ denote the two fixed lists of
residual scores. The permutation mean identity follows by summing
$s_{\pi(i)}-c_i$. With population variances over the finite lists,
\begin{equation}
 \label{eq:pairing-variance}\operatorname{Var}(d^\pi)=v_s+v_c
 -\frac{2}{N}\sum_i(s_{\pi(i)}-\bar s)(c_i-\bar c).
\end{equation}
If $c_i\le c_j$ and two screened partners satisfy $s_a\le s_b$, assigning
$(s_a,s_b)$ in that order rather than the reverse increases their product sum
by $(c_j-c_i)(s_b-s_a)\ge0$. Successive exchanges therefore maximize the
covariance for equally ordered lists and minimize it for oppositely ordered
lists. Equation~\eqref{eq:pairing-variance} then gives the exact variance bounds. The independent empirical
product has zero cross-covariance and variance $v_s+v_c$.

For the strict negative fraction, consider sorted unused lists. To maximize
matches $s<c$, visit the Cornell scores in ascending order. If the smallest
unused screened score is not below the current Cornell score, no unused
screened score can form a successful match to it. Otherwise match that smallest
screened score. Any optimal matching can be transformed to include this pair
without losing a successful match: if the current Cornell score already has a
larger screened partner, exchange it with the smallest one; that larger partner
also lies below any later Cornell score to which the smallest was assigned.
If either vertex was unmatched, a direct reassignment preserves or increases
the count. Induction proves maximality. Apply the same argument with the
roles exchanged and a weak inequality to maximize complementary matches
$s\ge c$. Subtracting this count from $N$ gives the exact minimum strict
negative count. Any unmatched scores can be assigned arbitrarily after the
maximum matching, because an additional successful edge would contradict its
maximality. The construction therefore attains both bounds with complete
one-to-one permutations and remains valid with ties.

\end{appendices}


\setlength{\bibsep}{4pt plus 1pt minus 1pt}
\renewcommand{\bibnumfmt}[1]{[#1]}

\end{document}